\documentclass[a4paper,12pt]{nature2}
\pdfoutput=1
\usepackage{graphicx}
\usepackage{times}
\usepackage{amsmath,amssymb,bm}
\usepackage{here}
\usepackage{multirow}
\usepackage{physics}

\title{Spin-orbital liquid state and liquid-gas metamagnetic transition on a pyrochlore lattice} 

\date{}

\author{
Nan~Tang$^{1,2\dagger}$, 
Yulia~Gritsenko$^{3,4\dagger}$, 
Kenta~Kimura$^{2,5\dagger}$,
Subhro~Bhattacharjee$^{6}$,
Akito~Sakai$^{1,2}$, 
Mingxuan~Fu$^{1,2}$,
Hikaru~Takeda$^{2}$, 
Huiyuan~Man$^{2,7}$,
Kento~Sugawara$^{8,9}$,
Yosuke~Matsumoto$^{2,10}$,
Yasuyuki~Shimura$^{2,11}$,
Jiajia~Wen$^{7,12}$,
Collin~Broholm$^{7}$,
Hiroshi~Sawa$^{8}$,
Masashi~Takigawa$^{2}$, 
Toshiro~Sakakibara$^{2}$,
Sergei~Zherlitsyn$^{4}$,
Joachim~Wosnitza$^{3,4}$,
Roderich~Moessner$^{13}$, 
Satoru~Nakatsuji$^{1,2,7,14,*}$
}

\begin{document}

\maketitle

\begin{affiliations}
\item Department of Physics, University of Tokyo, Tokyo 113-0033, Japan

\item Institute for Solid State Physics (ISSP), University of Tokyo, Kashiwa, Chiba 277-8581, Japan

\item Institut f\"ur Festk\"orper- und Materialphysik, Technische Universit\"at Dresden, 01062 Dresden, Germany

\item Hochfeld-Magnetlabor Dresden and W\"urzburg-Dresden Cluster of Excellence ct.qmat, Helmholtz-Zentrum Dresden-Rossendorf, 01328 Dresden, Germany

\item Department of Advanced Materials Science, University of Tokyo, Kashiwa, Chiba 277-8561, Japan

\item International Centre for Theoretical Sciences, Tata Institute of Fundamental Research, Bengaluru 560089, India

\item Institute for Quantum Matter and Department of Physics and Astronomy, Johns Hopkins University, Baltimore, Maryland 21218, USA

\item Department of Applied Physics, Nagoya University, Nagoya 464-8603, Japan

\item Synchrotron Radiation Research Center, National Institutes for Quantum Science and Technology, Hyogo 679-5148, Japan

\item Max Planck Institute for Solid State Research, Stuttgart 70569, Germany

\item Department of Quantum Matter, Hiroshima University, Hiroshima 739-8530, Japan

\item Stanford Institute for Materials and Energy Sciences, SLAC National Accelerator Laboratory, CA 94025, USA

\item Max-Planck-Institut f\"{u}r Physik komplexer Systeme, 01187 Dresden, Germany

\item Trans-scale Quantum Science Institute, University of Tokyo, Tokyo  113-0033, Japan

\end{affiliations}

\begin{flushleft} 
$^\dagger$These authors contributed equally to this work.
\end{flushleft}

\newcommand{\przro}{Pr${}_{2}$Zr${}_{2}$O${}_{7}$}

\begin{abstract}
Crystal structures with degenerate electronic orbitals are unstable towards lattice distortions that lift the degeneracy. While these Jahn-Teller distortions have profound effects on magnetism, they are typically unaffected by the onset of magnetic ordering because of a separation in energy scales. Here we show the contrary case in Pr$_2$Zr$_2$O$_7$, where orbital degeneracy remains down to the millikelvin range due to an interplay between spins and orbitals. Pr$_2$Zr$_2$O$_7$ is a multipolar spin ice with strongly localized 4f electrons in an even number configuration, giving rise to a non-Kramers doublet that carries transverse quadrupolar and longitudinal dipolar moments. Our study of ultrapure single crystals of \przro{} finds a comprehensive evidence for enhanced spin-orbital quantum dynamics of the non-Kramers doublet. This dynamical Jahn-Teller effect is encapsulated by the liquid-gas metamagnetic transition that is characteristic of spin ice being accompanied by strong lattice softening. This behaviour suggests that a spin-orbital liquid state forms on the pyrochlore lattice at low temperatures and low magnetic fields.
\end{abstract}


\newpage
\section*{Introduction}
Rich interplay of symmetries and competing interactions is at the heart of realizing novel phases of electronic matter by suppressing conventional orders. Spin-orbit coupled magnetic insulators offer a vibrant platform for such interplay including the realization of quantum spin liquids (QSLs) with fractionalized excitations\cite{LBalents_2010,MJPGingras_2014, YiZhou_2017,HTakagi_2019, CBroholm_2020} and of hidden order of high-rank multipoles\cite{PSantini_2009, AParamekanti_2020}. While a number of QSL candidate materials have been identified\cite{LBalents_2010, KRoss_2011,MJPGingras_2014,YiZhou_2017, BGao_2019,HTakagi_2019, CBroholm_2020, RSibille_2020}, almost all of them have been restricted to the systems based on time-reversal-odd effective spin-½ moments.

By contrast, time-reversal-even orbital degeneracy is known to be unstable toward Jahn-Teller (JT) distortions\cite{JahnTeller_1937} and to be lifted at much higher temperatures than magnetic instabilities, typically seen in transition metal systems, via Kugel-Khomskii type spin-orbital interactions in the absence of strong spin-orbit coupling\cite{KugelKhomski_1982,YTokura_2000}. Another famous case are the actinide dioxides\cite{PSantini_2009} (e.g. UO$_2$), intensively studied since 1960's, where the strong quadrupole-quadrupole interaction and magnetoelastic coupling lead to magnetic dipole and electric quadrupole order simultaneously, accompanied by a structural transition. It can be seen from the long history of condensed matter physics that suppressing orbital order down to low temperatures is extremely difficult, not to mention, obtaining a spin-orbital liquid state\cite{Feiner1997,GKhaliullin_2000,RFichtl_2005,GChen_2009,SNakatsuji_2012,PCorboz_2012}. Recently, the observation of JT liquid states has been reported in molecular magnets above the temperature scale of the JT transition that changes the spin states\cite{JahnTellerLiquid_2021}.

Here, we propose that rare earth systems, however, enable a much wider range of interplay between spins and orbitals, allowing for what we term a quantum “spin-orbital liquid”. Our primary interest is in even number electron systems with e.g. Pr$^{3+}$ and Tb$^{3+}$ ions, as they offer a striking interlocking between the spin and the orbital moment, as a result of the spin-orbital entanglement based on coulomb interactions as well as strong spin-orbit coupling. Namely, their ground states have low energy non-Kramers spin-½ moments whose longitudinal (dipolar) and transverse (quadrupolar/orbital) components are respectively odd and even under time reversal (Fig. 1{a}), leading to a rich implementation of the time-reversal and lattice symmetries\cite{SBLee_2012, RSchaffer_2013}. Concretely, the time-reversal even transverse components $S_{x}$, $S_{y}$ couple linearly to the lattice strain. By contrast, the time-reversal odd magnetic dipolar moment $S_{z}$ only couples to elastic strains at quadratic order in zero field. This peculiar symmetry of the non-Kramers doublet opens up the possibility of experimental probes to selectively and tunably couple to the longitudinal and the transverse components of the low-lying spin-orbital excitations. 

Such non-Kramers doublets can be found in the rare earth pyrochlores such as Tb$_2$Ti$_2$O$_7$\cite{JRau_2019}, Pr$_{2}X_{2}$O$_{7}$ ($X$ = Sn\cite{HDZhou_2008}, Ir\cite{YMachida_2010}, Zr\cite{KKimura_2013,MCHatnean_2014, SPetit_2016,JJWen_2017,YTokiwa_2018}, Hf\cite{RSibille_2016}). These pyrochlore magnets are known as candidates hosting quantum spin ice (QSI)\cite{MJPGingras_2014}, a QSL companion of the classical spin ice state. In classical spin ice, the Ising spins on the corner-sharing network of tetrahedra form a massively degenerate manifold of ``2-in, 2-out" states, similar to the proton pattern in water ice\cite{CCastelnovo_2012}. By creating ``3(1)-in, 1(3)-out" states via a single spin flip, two emergent magnetic monopoles with opposite charges can be generated and propagate diffusively in the ``vacuum” of ``2-in, 2-out" states\cite{CCastelnovo_2008}. Interactions between the transverse spin components may lead to quantum tunneling among the ``2-in, 2-out" configurations, and a resulting QSI ground state. Thus, the spin ice compounds based on non-Kramers ions have the exciting possibility to stabilize the QSI state as a quantum spin-orbital liquid.

Experimentally, we show that {in our ultrahigh quality single crystals of \przro{}, the spin-orbital degeneracy survives down to a very low temperature, exhibiting interesting magnetodistortive spin-orbital dynamics evidenced by our lattice-sensitive probes (Fig. 1{b}). This is distinct from the interesting physics of FeSc$_2$S$_4$\cite{GChen_2009, spinorbitalsinglet_2015},which is based around on an on-site singlet state. By combining insights drawn from high-resolution experiments and comprehensive theoretical analyses, we show the crucial role of magnetoelastic coupling in shaping the rich magnetic field-temperature ($B$-$T$) phase diagram (Fig. 1{c}) and pinpoint the characteristic signatures of a multipolar spin ice state\cite{SBLee_2012,APatri_2020} with enhanced low-energy spin-orbital dynamics. This non-Kramers setting offers a route towards a quantum spin-orbital liquid  characterised by  the combination of spin-orbital interlocking and frustrated spin ice correlations (Figs. 1{a}, 1{b}), which is clearly distinct from spin-orbital physics based on the Kugel-Khomskii description and hence allows for unprecedented symmetry enrichment of such liquid phases.}

\section*{Experimental results}
The ground state properties of Pr-based compounds have remained elusive despite intensive research efforts partially due to the difficulty to control disorder/structural distortions\cite{SMKoohpayeh_2014}. The non-Kramers ground state doublet is acutely sensitive to disorder/distortions, which, when strong enough, may lift the degeneracy, resulting in a non-magnetic state\cite{JJWen_2017, NMartin_2017, LSavary_2017, OBenton_2018}. On this account, we focus on a new generation of ultrahigh quality \przro{} single crystals identified via synchrotron X-ray (Extended Data Fig. 1, Extended Data Tables 1, 2), nuclear quadrupole resonance (NQR), and magnetization measurements (Extended Data Fig. 2). Clear indications of the improved sample quality  are very sharp NQR lines and a metamagnetic anomaly in the magnetization curves that are significantly sharper compared to those observed in other Pr-based pyrochlores (Extended Data Fig. 2, Extended Data Table 3, Methods), such as Pr$_{2}$Ir$_{2}$O$_{7}$\cite{YMachida_2010} and Pr$_{2}$Hf$_{2}$O$_{7}$\cite{RSibille_2016}.

As a synopsis of our experimental findings, Figure 1{c} presents the $B$-$T$ phase diagram of the ultrahigh quality \przro{} crystals.
Characteristic to spin ice materials, the $[111]$ magnetic field drives a crossover around $B_{\rm c} \sim 2.2$ T, which becomes a liquid-gas type first-order metamagnetic transition below $T_c = 60 \pm 10$~mK due to the condensation of staggered magnetic monopoles\cite{TSakakibara_2003, CCastelnovo_2008,TABojesen_2017}. 
In sharp contrast with classical spin ices (CSIs), the system exhibits quantum magnetodistortive spin-orbital dynamics and spin ice correlation over an extended $T$ and $B$ range, namely, $80$~mK $<T<400$~mK and $0$~T $<B< 2.2$~T (Figs. 1{b}, 1{c}). The enhanced spin-orbital dynamics owes its origin to the unusual coupling of the transverse quadrupolar component to the lattice due to the spin-orbital interlocking (Fig. 1{a}, Extended Data Fig. 5). In the following, we flesh out this picture in considerable details and provide an overall understanding of the rich magnetoelastic physics in this quantum spin-orbital liquid candidate. 

We start with the high-field regime in a magnetic field applied along the [111] direction. A distinctive characteristic of the new generation \przro~crystals is a kink in the magnetization ($M$-$H$) curve, marking the onset of a metamagnetic transition at $B_{\rm c}\sim 2.2$ T (Fig. 2{a}), which has not been clearly seen in previously reported samples (Extended Data Table 3). This metamagnetic anomaly is strongly anisotropic (Extended Data Fig. 3); it is absent for fields applied along the $[100]$ or $[1\bar{1}0]$ direction, consistent with a ferromagnetic Ising interaction $J_{zz}~\sim 1~{\rm K}~>0$ that stabilizes the spin ice state\cite{YMachida_2010, KKimura_2013}, confirming the relevance of spin ice physics (Methods). Above the kink at $B_{\rm c}$, the magnetization is almost flat, signaling an essentially polarized phase (Extended Data Fig. 4). However, in contrast to the CSI that exhibits a well-defined kagome-ice plateau and a  subsequent sharp metamagnetic jump in magnetization\cite{TSakakibara_2003}, \przro~only shows a gradual increase accompanied by a mild metamagnetic anomaly. The absence of the plateau in parallel with spin ice physics suggests a relative softening of the magnetic monopole excitation gap. This is naturally attributed to the transverse quadrupolar (orbital) components and their strong quantum fluctuations (see Eq. 10 in Supplementary Information)\cite{TABojesen_2017}.

In stark contrast to the relatively weak kink observed in the $M$-$H$ curve (Fig. 2{a}), the field-induced length change $\Delta L/L_{0}$ (with  sensitivity $\sim 10^{-10}$)  shows a sharp jump across $B_{\rm c}$, with $B \parallel \Delta L \parallel [111]$  (Fig. 2{b}). Here, we note two key aspects; (1) the distortions are anisotropic even for the same direction of the magnetic field (negative for $\Delta L \parallel$ [111] but positive for $\Delta L \parallel [1\bar{1}0]$ when $B\parallel [111]$), and (2) the anomaly at $B_c$ is {\it only} present for $B\parallel [111]$, as expected in a spin ice. A systematic temperature dependence of this anomaly is presented in Fig. 2{d}. In conjunction, the ultrasound velocity $\Delta v/v$ (with sensitivity of $\sim 10^{-6}$) of the transverse $(c_{11}-c_{12})/2$ elastic mode undergoes a remarkable softening (Fig. 2{c}) upon approaching the metamagnetic transition. All these features are well in line with the theoretical analyses for a multipolar spin ice incorporating both dipolar and quadrupolar (orbital) degrees of freedom, yet are clearly distinct from the behavior expected of the possible quadrupolar XY ordered states harboured in non-Kramers pyrochlores (see Sect. 5-7 of the Supplementary Information)\cite{APatri_2020}. Both the metamagnetic anomaly in $\Delta L/L_0$ and the related softening in $\Delta v/v$ only arise in a [111] magnetic field direction and cooling below $T \sim 400$ mK, indicating the temperature scale below which a dynamic spin ice manifold possibly develops through the spin-lattice interaction. The sharp lattice anomalies at the metamagnetic transition firmly establish the strong interplay between the orbital and spin degrees of freedom in \przro{}, with the latter being in a spin ice state at low magnetic fields. 

Corresponding to the metamagnetic jump in $\Delta L/L_{0}$ for $B \parallel \Delta L \parallel [111]$, a pronounced peak is observed in the linear magnetostriction coefficient $\lambda(B) = d(\Delta L/L_0)/dB$ centered at $B_{c}$ (Fig. 3{a}). The peak in $\lambda(B)$ exhibits an intrinsic field hysteresis for $T < 80$~mK. Namely, the peak in the magnetostriction coefficient appears at a slightly higher field in the up-sweep than in the down-sweep. Moreover, $\Delta v/v$ measured at 15~mK also develops hysteretic behavior around its minimum located close to $B_{c}$ (Fig. 2{c}, inset). Such hysteretic behavior indicates the first-order nature of the metamagnetic transition at the lowest measured temperatures. On warming, the magnetostriction peak broadens, and the field hysteresis in both $\lambda(B)$ and $\Delta v/v(B)$ disappears for $T \geq$ 80~mK (Fig. 2{c}, inset, Figs. 2{d}, 3{a}).  Correspondingly, the inverse of the peak amplitude, $1/ \lambda_{\rm peak}$, shows a $T$-linear dependence $1/\lambda_{\rm peak} \sim |T - T_{\rm c}|$ with $T_{\rm c}$ = 60 $\pm$ 10~mK (Fig. 3{b}). This and the above-mentioned hysteresis consistently reveal a critical end point (CEP) located at $T_{\rm c}$ = 60 $\pm$ 10~mK and $B_{\rm c} \sim 2.2$~T that terminates a line of first-order metamagnetic transitions, beyond which a crossover regime remains in the phase diagram (Fig. 1{c}). We note that the metamagnetic transition is not accompanied by spontaneous symmetry breaking and represents a liquid-gas transition (Fig. 1{c}).

Further indications of the enhanced magnetoelastic coupling come from the dielectric response. In Figs.~4{a} and 4{b}, we present the field dependence of the dielectric constant measured {at a frequency of $f=70$ Hz} {under} $B \parallel [111]$. At the lowest $T=$~63~mK, both the real part $\varepsilon_{1}$ and the imaginary part $\varepsilon_{2}$ show clear anomalies centered around $B_{c}$, indicating substantial magnetodielectric coupling. {In spin ice compounds, both inverse Dzyaloshinskii-Moriya (DM) interactions\cite{IDzyaloshinsky_1958, TMoriya_1960, ASarkar_2014, Lin_2015} and a finite electric dipole carried by the monopoles\cite{khomskii2012electric} lead to electric polarization. Particularly in non-Kramers systems, linear quadrupole-strain coupling can amplify magnetoelectric effects. We observe} two prominent differences from a CSI\cite{MSaito_2005}: (1) the signature of the kagome-ice plateau is absent, (2) $\varepsilon_{1}$ does not at all follow the initial rise of $M^2$ at low fields  (Fig.~4{a}, inset). {These features reveal additional contributions of the transverse components and their spin dynamics to the electric polarization.} Corresponding to the formation of the spin ice manifold below $T \sim 400$~mK, the metamagnetic signatures in the dielectric constant gradually develop on cooling and become much sharper toward $T = 63$~mK close to the CEP, with the two anomalies (the peak and the shoulder) in the imaginary part $\varepsilon_{2}$, almost merging into one (Fig.~4{b}, Methods). 

All our above data establish the twin experimental observations-- (1) strong spin-lattice coupling as evidenced by the lattice probes particularly at the first-order liquid-gas metamagnetic transition, and (2) absence of the kagome-ice plateau owing to the non-Kramers nature of the ground state doublet of \przro{}. In particular, the enhanced spin-lattice coupling reflects the relevance of a {\it linear}, on top of the usual quadratic, coupling between the low energy quadrupoles (orbitals) and lattice distortion as a consequence of interlocking between spins and orbitals (Fig. 1{a}, Extended Data Fig. 5, Methods). 

Next, we discuss key evidence for the spin-orbital Jahn-Teller dynamics observed below $B_{c}\sim 2.2$ T through ultrasound experiments. The zero-field temperature dependence of $\Delta v/v$ exhibits a significant softening of the acoustic phonon mode, following a Curie-Weiss like behavior down to $\sim$ 1~K (Fig. 4{c}, inset). This is a characteristic feature of the dynamic elastic properties due to the orbital degeneracy of the non-Kramers doublet. On further cooling, the softening continues without developing any sharp dip but instead reaching a smooth minimum at $T \sim 400$~mK {(Fig. 4{c})}. Below $T \sim 400$~mK, a slight upturn appears, ultimately saturating around $T \sim 80$~mK with a weak hysteretic behavior below 80 mK. A hysteresis also appears in the magnetostriction at low fields but only in this lowest $T$ range (Fig. 2{d}). Our observed softening of the acoustic modes in \przro{} differs fundamentally from those in the CSI compounds and other pyrochlore magnets that exhibit phase transitions, such as Yb$_{2}$Ti$_{2}$O$_{7}$ with a Kramers ground state doublet\cite{SBhattacharjee_2016}, and the spinel CdCr$_{2}$O$_{4}$\cite{SBhattacharjee_2011}. These observations clearly indicate the absence of any phase transition to long-range XY or Ising-like order and instead feature strong spin-orbital quantum dynamics to suppress their orderings (Methods). 

Another evidence for the low-$T$ spin-orbital dynamics comes from the field dependence of $\Delta v/v$; it exhibits further softening with increasing field toward the metamagnetic transition, which becomes substantially enhanced on cooling below $T \sim 400$~mK (Fig. 2{c}). 
At the lowest $T = 15$ mK, the smooth fractional change in $\Delta v/v$ is around one order of magnitude larger than that of the canonical CSI, Dy$_2$Ti$_2$O$_7$\cite{SErfanifam_2014}, providing firm evidence that the majority of Pr non-Kramers doublet remains dynamic down to $T = 15$~mK at zero field. 

In a spin ice manifold, the longitudinal (dipole) susceptibility is not expected to change for a CSI. Thus, the gradual upturn below the smooth minimum in the temperature dependence of $\Delta v/v$ (Fig. 4{c}) is most naturally ascribed to the transverse (quadrupole) susceptibility as discussed below. The same quadrupolar susceptibility is at play in  
$\Delta L/L_0$ {(Fig. 4{d}) and the associated linear thermal expansion coefficient along the [111] direction, $\alpha_{111} = d(\Delta L/L_0)/dT$ (Fig. 4{d}, inset) measured at $B \le 0.5$ T. Most notably, the temperature variation of $\Delta L/L_0$} mirrors that of $\Delta v/v$. The upturn in $\Delta L/L_0$ below $T \sim 400$ mK  is reflected in the sign change in $\alpha_{111}$ from positive to negative at $300$~mK, with the negative $\alpha_{111}$ vanishing rapidly with increasing magnetic field. As detailed in the next section, a possible unifying explanation for the field dependence of $\Delta v/v (T)$ and $\Delta L/L_0 (T)$ is the competing interplay between the transverse quadrupolar and longitudinal dipolar contributions to the elastic moduli.

\section*{Discussion based on Landau-Ginzburg theory}
A description to account for the above experiments can be obtained by considering the specific symmetries of the Pr-spins in \przro, in particular their non-Kramers nature on one hand, and those of the lattice on the other. In the presence of transverse quadrupolar (orbital) fluctuations and spin-lattice coupling, a coarse grained soft-spin Landau-Ginzburg (LG) theory provides a suitable framework for such an analysis (as explained in detail in Supplementary Information Sect. 4). 
{This LG theory systematically incorporates, starting from the microscopic Hamiltonian, the {\it linear} coupling between the transverse quadrupolar (orbital) components, and the lattice distortions along with the usual magnetoelastic couplings (Fig. 1{a}, Extended Data Fig. 5, Methods), and thus naturally accounts for the following aspects of the spin-orbital Jahn-Teller quantum dynamics in \przro{}} (Fig. 1{b}).

{First,} 
{the linear coupling between dipoles and magnetic field through the usual Zeeman coupling renormalizes the staggered magnetic monopole mass downwards, ultimately facilitating its condensation at the liquid-gas metamagnetic transition.}
{The} sharp liquid-gas metamagnetic signatures in $\Delta L/L_0$ and $\Delta v/v$ (Figs. 2{b}-{d}) relative to the weak anomaly observed in $M$ (Fig. 2{a}) stem from the sensitivity of the elastic properties to the jump in the magnetic monopole density~while the magnetization, different from the monopole density, almost smoothly changes across the transition. 

{Second}, the LG theory reproduces the strong softening as a renormalization of the elastic moduli in a magnetic field as seen in the experiment. The anisotropy characteristic of spin-orbit coupled rare earth pyrochlores manifests itself through the extreme directional sensitivity of the magnetostriction as well as the elastic moduli renormalization. 

{Third}, $\Delta L/L_0$ along $[111]$ and $\Delta v/v$ 
couple to the same (quadrupolar and dipolar) susceptibilities within the LG theory albeit with different coefficients, thus accounting for the qualitative resemblance in their temperature dependences near zero field {(Figs. 4{c}, 4{d})}. The softening is a generic feature of magnetoelastic coupling in both $\Delta v/v$ and $\Delta L/L_0$ and receives contributions from both the dipolar and quadrupolar/orbital fluctuations. Notably, the magnetic origin of this softening around $T \sim 400~$mK is evident from its suppression under an external field. The gradual hardening without the presence of sharp features in our high-quality samples can be naturally accounted for within a quantum spin ice (QSI) phenomenology, where the quantum transverse (quadrupolar) fluctuations dominate at low energy but can be suppressed by a magnetic field pinning the dipoles. This is further consistent with the suppression of the negative linear thermal expansion coefficient $\alpha_{[111]}$, by a magnetic field (Fig. 4{d}, inset).

\section*{Summary and Perspectives}
Our comprehensive experiments combined with theoretical descriptions demonstrate that the intertwined spin-orbital degrees of freedom of non-Kramers doublet remain dynamic in the low-field regime down to at least $\sim 80$~mK, and such dynamics persists for the majority of Pr sites even down to 15~mK in our ultrahigh quality \przro{} crystals. 
We clarify the significant role of the spin-orbital interlocking and the consequent coupling of the lattice to the transverse quadrupolar component (Fig. 1{a}) in the spin-orbital dynamics observed at zero and low fields in \przro. The dynamical Jahn-Teller effect assists quantum tunneling (Fig. 1{b}) and thus provides a promising route toward a quantum spin-orbital liquid as an example of QSI states. 

In fact, the experimental realization of coherent quasiparticle excitations\cite{ABanerjee_2008, KRoss_2011, SBLee_2012, OBenton_2012, MJPGingras_2014} has been suggested in the same temperature region below $\sim400$~mK\cite{KKimura_2013,YTokiwa_2018} and their further confirmation is a captivating topic for future investigations using dynamical probes, such as inelastic neutron scattering and Raman spectroscopy\cite{ASeth_2022}. Looking ahead, the linear spin-lattice coupling provides a 'direct' coupling channel for strains to sense and manipulate magnetic monopoles. This application of strain differs from the application of a magnetic field in that strain is not directional with respect to the magnetic dipole moment -- monopole hopping may be enhanced without having a preferred direction impressed upon them. While there are technological challenges in scaling down such manipulations to the nanoscale, this holds the promise of new ways of probing the physics of fractionalization and quantum spin liquids in topological magnets.

\begin{addendum}
\item We thank Y. Motome, Y. Kato, T. A. Bojeson, S. Nakamura, N. Kawashima, A. A . Nugroho, H. Kusunose and S. Onoda, for helpful discussion. This work is partially supported by JST-CREST (JPMJCR18T3), JST-PRESTO (JPMJPR15N5), and by Grants-in-Aid for Scientific Research (JP19H00650) from JSPS. Institute for Quantum Matter, an Energy Frontier Research Center was funded by DOE, Office of Science, Basic Energy Sciences under Award \# DE-SC0019331. The use of the facilities of the Materials Design and Characterization Laboratory at the Institute for Solid State Physics, The University of Tokyo, is acknowledged. S.B. acknowledges funding from a Max Planck Partner group Grant at ICTS, hospitality of visitors program at MPIPKS, Dresden and ISSP, UTokyo; SERB-DST (India) for funding through project grant No. ECR/2017/000504 and the support of the Department of Atomic Energy, Government of India, under project no.12-R\&D-TFR-5.10-1100 and RTI4001. We acknowledge support of the HLD at HZDR, member of the European Magnetic Field Laboratory (EMFL). This work was in part supported by the Deutsche Forschungsgemeinschaft  under grants SFB 1143 (project-id 247310070) and the W\"urzburg-Dresden Cluster of Excellence on Complexity and Topology in Quantum Matter–$ct.qmat$ (EXC 2147, project-id 390858490).

\item[Contributions] 
S.N. conceived the project and planned the experiments. S.N., J.W., and C.B. supervised experiments.  K.K. and S.N. grew the single crystals. N.T., A.S. performed thermal expansion/magnetostriction measurements and N.T., M.F., A.S. analyzed the data. Y.G., and S.Z. performed ultrasound measurements and analyzed the data. K.K. and Y.M. performed dielectric measurements and K.K. analyzed the data. Y.M., K.K., and J.-J. W. performed specific heat measurements and N.T. and Y.M. analyzed the data. T.S., Y.S., K.K., N.T. performed magnetization measurements, and K.K and N.T. analyzed the data. K.S. and H.S. collected and analyzed the synchrotron X-ray diffraction data. H.T. and M.T carried out the NQR measurements and analyzed the data. S.B. and R.M. wrote the theoretical notes in Supplementary Information. S.N., N.T., S.B., M.F., R.M., Y.G.,K.K. wrote the main text and made the figures. N.T., M.F., K.K., S.N., Y.G., H.M. wrote the Methods. All of the authors discussed the results and commented on the manuscript.

\item[Competing Interests] The authors declare that they have no competing interests.
\item[Corresponding authors]
Correspondence and requests for materials should be addressed to S.N.
(email: satoru@phys.u-tokyo.ac.jp).
\end{addendum}

\newpage
\begin{figure}[ht]
 \begin{center}
  \includegraphics [keepaspectratio, scale=1.3]  {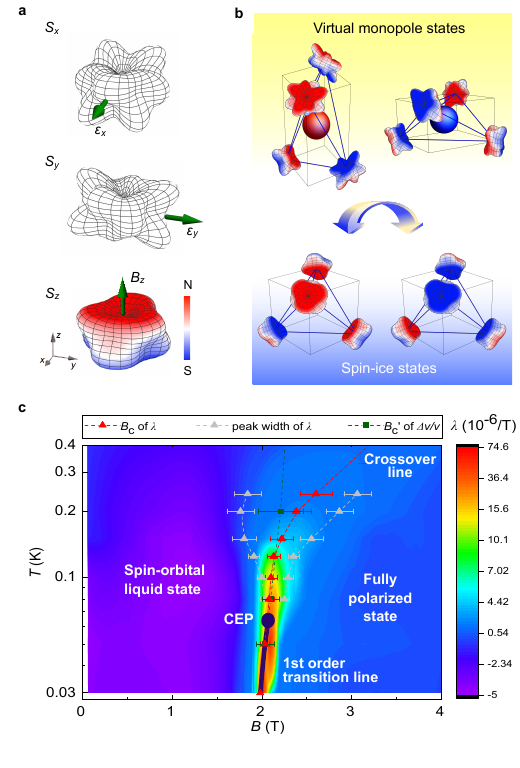}
\end{center}
\end{figure}
   \normalsize{{\bf Figure 1 $|$ Spin-orbital interlocking in the non-Kramers doublet of the multipolar spin ice \przro{} and magnetic-field tuning of its ground state with spin-orbital quantum dynamics.}
{\bf a}, The eigenstates with negative eigenvalue of each pseudospin component $S= (S_x, S_y, S_z)$ of the non-Kramers doublet in \przro. The top two are time reversal even $S_x$, $S_y$ (quadrupolar/orbital) components. The arrows indicate the strain ($\varepsilon_x$ and $\varepsilon_y$) directions that linearly couple to the orbitals. The bottom is the magnetic dipolar component $S_z$ with the blue-to-red gradation indicating magnetization. {\bf b}, Illustrations of the tunneling between two different ``two-in, two-out" states through virtual magnetic monopole states in distorted tetrahedra. These virtual ``one(three)-in, three(one)-out" states are stabilized through a (e.g., tetragonal) elongation (left) /compression (right) by the dynamical Jahn-Teller effect. The red (blue) ball placed at the center of the elongated (compressed) tetrahedron represents a magnetic monopole with positive (negative) charge. {\bf c}, Field ($B$) vs. temperature ($T$) phase diagram under $B \parallel$ [111]. The color of the contour plot indicates the value of magnetostriction coefficient $\lambda(B) = d(\Delta L/L_0)/dB$ for $\Delta L \parallel$ [111], as defined in the scale bar. The solid line indicates the first-order liquid-gas transition at $B=B_{\rm c}$ separating the spin-orbital liquid state and the fully polarized state. The solid circle indicates the critical end point (CEP)  located at (60 $\pm$ 10~mK, $\sim$ 2.2~T), beyond which it changes into the crossover line (red broken line) defined by the peak positions of $\lambda$ (red triangles). The anomaly position at the critical field $B_{\rm c}$ is frequency dependent, leading to a shift of about $35 \%$ between the magnetostriction and ultrasound (MHz) probes. This results in a normalized $B_c'=B_c/1.36$ (squares), where $B_{\rm c}$ is taken from ultrasound measurement. The error bar is defined as the peak width at 90\% of its maximum amplitude.} The width of the crossover regime is defined by the peak width of $\lambda$ (grey triangles). The upper threshold of the phase diagram is 0.4~K where the ultrasound velocity exhibits a minimum due to strong lattice softening. The error bars related to $\lambda$ are explained in Methods.

\label{Fig:Fig1}

\newpage
\begin{figure}[ht]
 \begin{center}
  \includegraphics [keepaspectratio, scale=1.4]  {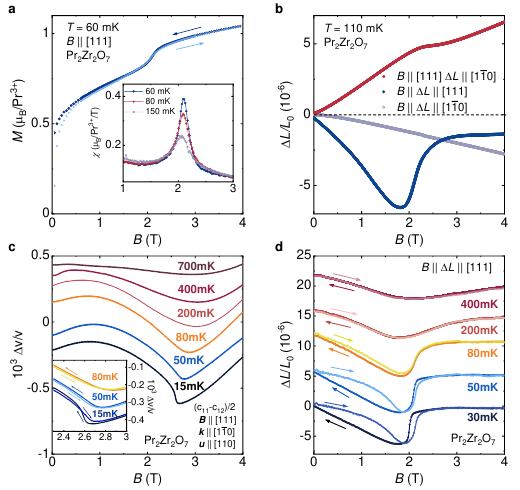}
\end{center}
\end{figure}
 \normalsize{{\bf Figure 2 $|$ First-order liquid-gas metamagnetic transition and strong lattice anomalies in \przro.}
 {\bf a}, Field dependence of the magnetization of \przro{} in a field $B$ $\parallel$ [111], obtained at $T$ = 60~mK. The metamagnetic anomaly is observed at $B_c$ = 2.2~T. The inset shows the susceptibility $dM/dB$ obtained at various temperatures below 150~mK. {\bf b}, Field dependence of the magnetostriction $\Delta L/L_0$ at $T=110$~mK under three different configurations: i) $B \parallel$ [111], $\Delta L \parallel$ [1$\bar{1}$0], ii) $B \parallel \Delta L \parallel$ [111], iii) $B\parallel \Delta L \parallel$ [1$\bar{1}$0]. The metamagnetic anomaly is only absent in the configuration iii) (Methods). {\bf c}, Field dependence of the sound velocity change, $\Delta v/v$, for the acoustic $(c_{11}-c_{12})/2$ mode measured under $B$ $\parallel$ [111] at $f$ $\sim 110$~MHz. 
The inset shows the hysteretic behavior of the sound velocity around $B_c$ found for $T$ $\leq$ 80~mK. All of the data are shifted along the $y$ axis for better visuality.} {\bf d}, Field dependence of the magnetostriction $\Delta L/L_0$ obtained at various temperatures. The arrows indicate the field sweep direction in the field cycles. Again, all of the data curves are shifted along the $y$ axis for clarity. 
\label{Fig:Fig2}

\clearpage
\begin{figure}[ht]
 \begin{center}
  \includegraphics [keepaspectratio, scale=1.4]  {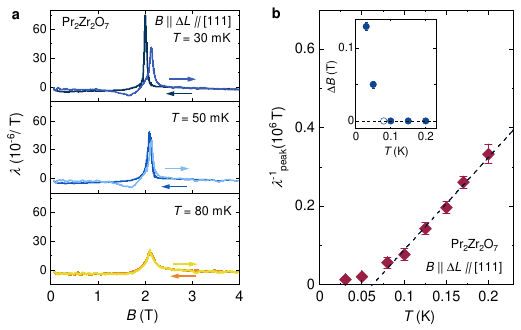}
\end{center}
\end{figure}
   \normalsize{{\bf Figure 3 $|$ Low-lying critical end point of the liquid-gas metamagnetic transition in \przro.} {\bf a}, Field dependence of the magnetostriction coefficient $\lambda(B)$ = $d(\Delta L/L_0)/dB$ at selected temperatures $T$ = 30, 50, 80~mK for $B \parallel \Delta L \parallel$ [111]. The arrows indicate the field sweep direction. A pronounced metamagnetic anomaly is observed as a sharp peak at $B_c$ $\sim$ 2.2~T, and becomes broader with increasing temperature. {\bf b}, Temperature dependence of the inverse  of the peak value $\lambda_{peak}$ which is taken from down sweep data. The linear fit (broken line) intersects at 60 $\pm$ 10~mK, indicating the position of the low-lying critical end point ($T_c = 60 \pm 10$~mK, $B_c \sim 2.2$~T). The error bars stem from the scattering of the data points. The inset shows the temperature dependence of $\Delta B$ = $B_c^{up}-B_c^{down}$. $B_c^{up}$ ($B_c^{down}$) is the critical field determined from the position of $\lambda_{\rm peak}$ during the up (down) sweep of the magnetic field. The error bars are determined by 1$\sigma$ of Lorentzian fit.}
\label{Fig:Fig3}

\newpage
\begin{figure}[ht]
 \begin{center}
  \includegraphics [keepaspectratio, scale=1.4]  {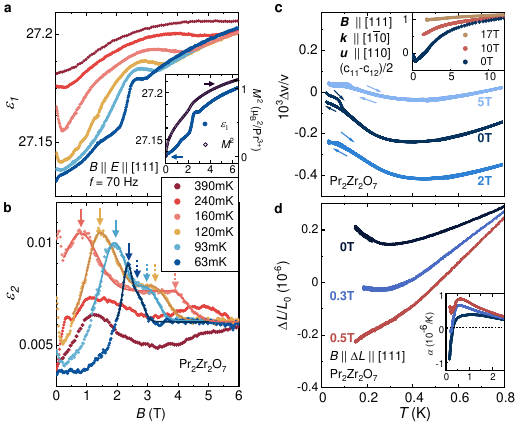}
\end{center}
\end{figure}
 \normalsize{{\bf Figure 4 $|$ Evidence for magnetodistortive dynamics: dielectric and length change anomalies and strong lattice softening in \przro.}
{\bf a, b}, Field ($B$) dependence of the ({\bf a}) real ($\varepsilon_1$) and ({\bf b}) imaginary part ($\varepsilon_2$) of the dielectric constant at various temperatures measured with a frequency $f$ of 70~Hz, under $B$ $\parallel$ $E$ $\parallel$ [111]. The circles denote the experimental data and solid lines represent the fit to the data using a bi-Gaussian function (Methods). The inset shows the field dependence of $\varepsilon_1$ at $T$ = 63~mK, compared with $M^2$ at $T$ = 65~mK. The arrows in ({\bf b}) represent anomalies (a peak and a shoulder) in $\varepsilon_2$.
{\bf c}, Temperature dependence of the sound velocity, $\Delta v/v$ for the acoustic $(c_{11}-c_{12})/2$ mode under $B$ $\parallel$ [111] at $f \sim 110$~MHz. 
The arrows indicate cooling/warming process. The data are shifted according to the relative change of $B$ dependence of $\Delta v/v$ at 200 mK in Fig. 2{\bf c}. The shift for the 5 T data was approximated by a linear extrapolation of $\Delta v/v (B)$ at 200 mK. The inset shows velocity of the same acoustic mode at different magnetic fields below 15~K. 
{\bf d}, Temperature dependence of the length change $\Delta L/L_0$ for $B\leq 0.5$ T at $B$ $\parallel$ [111]. The inset shows the thermal expansion coefficient $\alpha(T) = d(\Delta L/L_{0})/dT$ for the same configuration as in the main panel.  $\alpha(T)$ at $B$ = 0~T (black) remains nearly constant with a positive value down to $\sim 0.4$ K and exhibits a sign change at 0.3~K. This negative thermal expansion is suppressed by a small magnetic field of $B$ = 0.3~T.}

\label{Fig:Fig4}

\clearpage
\begin{methods}
\section*{Sample preparation} 
Single crystals of \przro~were grown from polycrystalline feed rods using a high temperature Xenon type optical floating zone furnace (Crystal Systems Co., model: FZ-T-12000-X-VPS-B) at ISSP, University of Tokyo, following the same procedure described in the past studies\cite{KKimura_2013,SMKoohpayeh_2014}. The grown crystals are green in color with good transparency, indicating the full elimination of Pr$^{4+}$. Small pieces with an approximate linear dimension of 1~mm are cut from a single crystal rod of length $\sim$ 70~mm and diameter $\sim$ 3~mm. The crystal orientations were checked by a backscattering Laue X-ray diffractometer (Photonic Science) prior to the measurements.

\section*{Crystal Structure Analysis by Single Crystal Synchrotron X-ray Diffraction}
The high-quality samples displaying the metamagnetic transition were characterized by single-crystal synchrotron X-ray diffraction on BL02B1 at SPring-8. The measurements were performed at 20~K with a wavelength of 0.35639(8)~\AA, which corresponds to a photon energy of 34.97 keV. The crystal structure was refined by a full-matrix least-squares procedure with anisotropic displacement parameters using the SHELXL-97 program\cite{Sheldrick_2008}; the initial atomic positions were determined using SIR2004\cite{MBurla_2005}. Extended Data Table 1 and 2 summarize the resulting lattice parameters and atomic positions, respectively. The refinement gives the expected cubic $Fd$$\bar{3}$$m$ pyrochlore structure and lattice parameters consistent with previously reported values\cite{Tabira_2000}.
To check for Pr-Zr site mixing, we further performed constrained structural refinements of the structure factor data\cite{MSakata_1990}. In the refinement, values of $x$ and $y$ in (Pr$_{1-x}$Zr$_x$)$_2$(Zr$_{1-y}$Pr$_y$)$_2$O$_7$ are tuned within a range of 0 to 0.04 with a 0.002 increment. Extended Data Fig. 1 shows the contour plot of the reliability factor $R$1, which displays a clear minimum around $x = 0$ and $y = 0$ with $R$1 = 2.06\%, indicating negligible Pr-Zr site mixing. Moreover, the possibility of Zr site deficiency $\delta$ is examined via Rietveld refinement, in which $R$1 reaches a minimum of 1.97\% at $\delta$ = 0.006(2). Inclusion of O site deficiency does not improve the $R$1 value, suggesting that O site deficiency is statistically insignificant from zero. Overall, the structural analyses conclusively eliminate the Pr-Zr mixing and off-stoichiometry beyond \% level in the high-quality samples with the metamagnetic signature.

\section*{Thermal expansion and magnetostriction measurements}
The linear thermal expansion and magnetostriction were measured using a high-resolution capacitive dilatometer\cite{RKuchler_2012}, which was installed in a dilution refrigerator equipped with a 16~T superconducting magnet (Oxford instruments). The body of the dilatometer consists of an upper capacitance plate and a mobile part that is connected to the external frame by two flat leaf springs. The sample with two polished parallel surfaces (either normal to [111] or [1$\bar{1}$0] axis) was placed on the center of the body and is clamped by tightening the lock screw. In the measuring capacitance range of our study ($\sim$ 21~pF), the springs exert a small force of approximately 3.0 N perpendicular to the sample surface, without differential contraction or sheer strain. The change in sample length during temperature or magnetic field sweeps induces vertical movement of the upper capacitor plate relative to the lower one; the relative length change $\Delta L$ is then deduced from the capacitance response of the dilatometer, which is recorded by a capacitance bridge (Andeen-Hagerling 2550A~1kHz). A high resolution of $10^{-6}$~pF is achieved in the absolute capacitance value, which corresponds to a sensitivity of $10^{-10}$ in $\Delta L/L_0$. The SN ratio is improved by using superconducting coaxial cables. An annealed silver wire is used as a thermal link between the sample stage and the mixing chamber, allowing for a stable base temperature of 30 mK in our measurements. A demagnetization correction was of the order of 50 mT at 2.5 T and was neglected in the presentation of the magnetostriction results. In the main text, field dependence of the magnetostriction $\Delta L/L_0$ under three different configurations are shown: i) $B \parallel$ [111], $\Delta L \parallel$ [1$\bar{1}$0], ii) $B \parallel \Delta L \parallel$ [111], iii) $B\parallel \Delta L \parallel$ [1$\bar{1}$0]. Only the configuration iii) in Fig. 2(b) is shown in arbitrary units. 

The error bars for $B_{\rm c}$ of $\lambda$ in Fig. 1c are determined by $1\sigma$ of Lorentzian fit. The peak width of $\lambda$ are obtained by the difference between the maxima and the minima of $d\lambda/dB$. The error bars are then determined by the scattering of the data points of $\Delta L/L_0$, as $d\lambda/dB$ is a second-order derivative of $\Delta L/L_0$.

\section*{Magnetization measurements}
DC magnetization measurements were performed at temperatures from 150~mK down to 60~mK in magnetic fields up to 14.5~T using a capacitive Faraday magnetometer with a dilution refrigerator at ISSP\cite{TSakakibara_1994}. The magnetometer is highly sensitive and allows for detection of small magnetic moments of the order of 10$^{-5}$ $\sim$ 10$^{-6}$~emu. The capacitive Faraday magnetometer measures the magnetic force $F = MG$ exerted on a sample due to a magnetic field gradient $G$. In the present study, a field gradient of $G$ = 3~T/m was applied to the sample, and the resulting magnetic force was detected by a force-sensing capacitor. The sample magnetization is obtained as $M$ = $\frac{\varepsilon_0kS}{G_z}$ $\frac{1}{C (G=0)-C (G\neq0)}$, where $C$ ($G$=0) is the capacitance response at $G$ = 0, which reflects the magnetic torque contribution $\bm{M}$ $\times$ $\bm{H}$. This torque contribution is subtracted from $C$ ($G$=3) to obtain the real magnetization.

\section*{Nuclear quadrupole resonance (NQR) measurements}
Single-crystal $^{91}$Zr (nuclear spin $I = 5/2$) NQR measurements on sample \#1, \#2, and \#3 (Extended Data Fig. 2b) were conducted using a conventional pulse-echo method at 4.2~K. The zero-field NQR spectra were obtained by integrating the spin-echo signal at discrete frequencies. The threefold rotation symmetry of Zr sites about the [111] crystallographic axis ensures an axially symmetric electric field gradient, namely, \textit{V$_{xx}$} = \textit{V$_{yy}$} = $\frac{1}{2}$\textit{V$_{zz}$}. As a result, the NQR spectra contains two peaks located at \textit{$\nu_Q$} (\textit{I}$_z$ = $\pm$ 1/2 $\leftrightarrow$  $\pm$ 3/2 transition) and  2\textit{$\nu_Q$} (\textit{I}$_z$ = $\pm$ 3/2 $\leftrightarrow$  $\pm$ 5/2 transition), where \textit{$\nu_Q$} is the nuclear quadrupole frequency. We observed the higher-frequency peak centered at 2$\nu_Q \sim$ 17~MHz, and estimated its full width at half maximum (FWHM) via fitting to a Lorentzian function.

\section*{Ultrasound measurements}
Ultrasound measurements were performed using a phase sensitive pulse-echo detection technique. Resonance lithium niobate (LiNbO$_3$) transducers were glued to the sample to excite and detect acoustic waves. In Fig.~2{c} and Fig.~4{c} we show results of sound velocity changes, $\Delta v/v$, with \textit{\textbf{k}} $||$ [1$\bar{1}$0], \textit{\textbf{u}} $||$ [110]  (where \textit{\textbf{k}} is the wave vector, \textit{\textbf{u}} is the polarization of the acoustic wave), which corresponds to  $(c_{11}-c_{12})/2$ acoustic mode. The elastic moduli, $c_{ij}$, are related to the sound velocity, $v$, by $c_{ij}=\rho v^{2}$, where $\rho$ is the mass density. For the relatively small changes ($\Delta v/v < 10^{-2} $) one can use $\Delta c/c \approx 2 \Delta v/v$. The ultrasound frequency was 110 MHz. The first echo (three transmissions through the sample) was used in these measurements. A calibrated RuO$_{2}$ resistor, directly attached to the samples was used for thermometry. The measurements were performed in a top-loading dilution refrigerator combined with a commercial 20~T superconducting magnet. Before each field sweep we demagnetized the magnet at a sample temperature of $\sim 0.9$~K and then cooled the sample to the desired temperature (zero-field-cooled conditions). A demagnetization correction was neglected in the presentation of the ultrasound results.

\section*{Dielectric measurements}
For dielectric measurements the crystals were cut into thin plates with the widest plane parallel to the [111] direction. Subsequently, silver electrodes were vacuum deposited onto the plate surfaces. The dielectric constant $\varepsilon$ under $B$ along the [111] direction was measured using a capacitance bridge (Andeen-Hagerling, model 2700A) with various frequencies (70 Hz $<$ $f$ $<$ 20 kHz). The measured value of $\varepsilon$ includes a frequency dependent background coming from coaxial cables. Since absolute values of $\varepsilon$ are not discussed in the present study, we show the measured value of $\varepsilon$ without any background subtraction. A demagnetization correction was made with a demagnetization factor of $N = 1/3$ and $N$ = 1 for the magnetization and dielectric measurements, respectively, by taking account of the sample shape\cite{AAharoni_1998}.

\section*{Specific heat measurements}
We measured the specific heat $C_{\rm P}$ at the temperature range of $0.08$ K $< T < 0.4$ K in zero magnetic field using a dilution refrigerator (Oxford instrument) for sample \#1 and a dilution refrigerator insert in the Physical Properties Measurement System (PPMS, Quantum Design) for sample \#2. We compared their analyses with that of sample \#3 taken from Ref. \citeonline{KKimura_2013} in Extended Data Figs. 2{\bf c} and 6{\bf a}-{\bf c}. Specific heat of sample \#1 (\#2) above 0.4 K is taken from Ref. \citeonline{YTokiwa_2018} (Ref. \citeonline{KKimura2_2013}).

\section*{Sample quality dependence of physical properties}
Previous inelastic neutron scattering studies on lower-quality samples show evidence of randomly distributed structural disorder in Pr$_{2}$Zr$_{2}$O$_{7}$, for which "off-centering" of the Pr$^{3+}$ ions is the most likely scenario\cite{JJWen_2017}. Such disorder may lift the degeneracy of the non-Kramers doublet ground state, and thereby significantly affect the magnetic and thermodynamic properties of Pr-based pyrochlores. Minimizing the disorder is therefore essential for investigating the intrinsic low-temperature properties of Pr$_{2}$Zr$_{2}$O$_{7}$. Below, we show sample characterization via magnetization, nuclear quadrupole resonance (NQR) and specific heat measurements, which indicate a step-change improvement in sample quality for our present crystals in comparison with those reported earlier.

Extended Data Fig. 2 summarizes the magnetization curves, the NQR lineshapes and magnetic specific heat $C_{\rm M}$ obtained on three samples that are different in quality, labeled as \#1, \#2, and \#3. Sample \#1 has a vanishingly small Curie-Weiss temperature of $T_\theta\sim - 0.05$ K, and its NQR linewidth ($\sim$ 100 kHz) is the narrowest among the three samples, indicating its best quality. A remarkable feature of sample \#1 is an apparent metamagnetic anomaly at $\sim$ 2.2 T in the magnetization, which has not been reported in earlier studies (Extended Data Table 3). Accompanying the weakened metamagnetic anomaly in sample \#2 is an increased magnitude of the NQR linewidth and an increased width of the hump in $C_{\rm M}$ with $T_\theta\sim - 0.4$ K; the transition is no longer observable in the lowest quality sample \#3 with $T_\theta\sim -1.4$ K, instead a substantially broadened NQR lineshape and width of the hump in $C_{\rm M}$ are observed. These results indicate that the metamagnetic transition is a distinct property of the high-quality samples. In addition, the better the sample is, the smaller the absolute value of $T_\theta$ is. Our best sample has a Curie-Weiss temperature of $T_\theta\sim -0.05$ K, which is at least an order of magnitude less than the previously reported values. The best quality samples with $T_\theta\sim -0.05$ K were used for magnetization, magnetostriction and ultrasound measurements; the dielectric constant was measured on samples with $T_\theta\sim -0.4$ K, having similar quality as sample \#2.

\section*{Anisotropy in the low temperature magnetization curve}
As shown in Extended Data Fig. 3, \przro{} exhibits strong anisotropy in the saturated $M$ along the high symmetry directions, which are consistent with a local [111] Ising anisotropy with a magnetic moment $g_\text{J} = \mu_\text{eff} = 2.5~\mu_{\rm B}$\cite{KKimura2_2013}. Rather than a plateau, the [111] $M$ curve displays a weak anomaly at $B_\text{c} \sim$ 2.2 T. These features resemble well the metamagnetic anomaly found in other Pr-based pyrochlores, such as Pr$_2$Ir$_2$O$_7$\cite{YMachida_2010} and Pr$_2$Hf$_2$O$_7$\cite{RSibille_2016}. The critical magnetization ($M_c \sim$ 0.8 $\mu_\text{B}$/Pr$^{3+}$) is close to ($\mu_\text{eff}$/3 = 0.83 $\mu_\text{B}$/Pr$^{3+}$), which provides another evidence for the liquid-gas transition due to the condensation of staggered magnetic monopoles\cite{TSakakibara_2003}. An effective nearest neighbor interaction can be extracted from the metamagnetic field: $J_\text{eff} = \mu_\text{eff}B_\text{c}/6k_\text{B} \sim 0.7$ K. The creation energy of a magnetic monopole is thus estimated to be $2J_\text{eff} \sim 1.4$ K.

\section*{Crystal electric field (CEF) calculation of Van Vleck susceptibility}
The field dependence of the magnetization of \przro{} does not saturate even up to 14.5 T (Extended Data Fig. 4). To examine the Van Vleck contribution, the single-ion susceptibility is calculated using the CEF scheme. The calculation procedure and detailed parameters follow the past study of Ref. \citeonline{KKimura_2013}.

The magnetic susceptibility is assumed to take the form of $\chi = \chi_0 / (1 + \lambda\chi_{\rm 0})$, where $\chi_{\rm 0}$ is the single ion susceptibility calculated using the Van Vleck formalism\cite{VVleck_1932}.

\begin{equation}
 \chi_0 = \sum_{i,j,E_i=E_j}\frac{|<i|\vec{m}\cdot \vec{e_H}|j>|^2}{k_BT}\rho_i+
 \sum_{i,j,E_i\neq E_j}\frac{|<i|\vec{m}\cdot \vec{e_H}|j>|^2}{E_j-E_i}(\rho_i-\rho_j).
 \label{vv}
\end{equation}

Here, the first term is the temperature dependent Curie term $\chi_{\rm Curie}$ and the second term is the temperature-independent Van Vleck term $\chi_{\rm vv}$. $\vec{m}$ is the magnetic moment operator, $\vec{e_H}$ is the direction of the applied field, and 
${\rho_i} = e^{ \text{-} {\beta} {E_i}}/Z$ is the Boltzmann factor with the partition function $Z$. $i, j$ run over all the crystal field eigenstates. $\chi_0$ is averaged over the four Pr$^{3+}$ sites, which are differently oriented with respect to $\vec{m}$.

As shown in Extended Data Fig. 4 , after subtracting the Van Vleck term $M=\chi_{\rm vv}B$, the magnetization almost saturates around $B = 10$~T. In comparison with the case of CSI where the magnetization saturates right above the metamagnetic field $B_{\rm c}$ (Extended Data Fig. 3), the saturation field is much higher than $B_{\rm c}$ for Pr$_2$Zr$_2$O$_7$. This is consistent with the fact that Pr$_2$Zr$_2$O$_7$ has substantial transverse exchange coupling, compared to the CSI Dy$_2$Ti$_2$O$_7$ and Ho$_2$Ti$_2$O$_7$.

\section*{Positions of anomalies in the imaginary part of the dielectric constant}
For an unbiased determination of the positions of anomalies (peak and shoulder) in $\varepsilon_2(B)$ (Fig. 4{b}), we made a peak search employing the sum of the two bi-Gaussian functions $F(B)$:
 
\begin{equation}
\varepsilon_2 (B) = \sum_{i=1,2}F_i(B)
\label{biGaussian1} 
\end{equation}

\begin{equation}
F_i(B)={y_i}^0+h_i \times e^{{-(B-B_i)^2}/2{\omega_{ij}}^2}, \omega_{ij}^2=\left\{ \begin{array}{ll}
\omega_{i1} & (B < B_i)\\
\omega_{i2} & (B > B_i)\\
\end{array} \right.
\label{biGaussian2} 
\end{equation}

Here, $i = 1, 2$ represents the anomalies at a lower $B$ and a higher $B$, respectively. ${y_i}^0$ is the constant offset of $\varepsilon_2$, $h_i$ is the peak height, $B_i$ is the center position of the peak, and  $\omega_{ij}$ is the peak width taking a different value for $B < B_i$ and $B > B_i$. In the peak search, only the data around the anomalies were used and ${y_1}^0$ was fixed to zero to avoid complexity. This fitting function well reproduces the two anomalies in $\varepsilon_2(B)$ for all temperatures below 160~mK. 
The fitting results are shown in Fig. 4{b} in the main text.

\section*{Anomalies of the sound velocity in other systems} 
The smooth minimum and gradual upturn observed in the temperature dependence of $\Delta v/v$ below $T \sim 400$~mK (Fig. 4{c}) signal the onset of enhanced spin-orbital dynamics and provide a clear indication that any phase transitions to long-range XY or Ising-like order is absent down to the lowest measured temperature. Hence, the degeneracy of the non-Kramers ground state doublet is preserved, at least down to $T \sim 80$~mK and most likely to 15~mK, as we discuss in the main text. 
In fact, the temperature dependence is far different from those observed cases in the CSI compounds and other pyrochlore magnets that exhibit phase transitions, such as Yb$_{2}$Ti$_{2}$O$_{7}$ with a Kramers ground state doublet\cite{SBhattacharjee_2016}, and the spinel CdCr$_{2}$O$_{4}$\cite{ SBhattacharjee_2011}. In the CSI compounds Dy$_{2}$Ti$_{2}$O$_{7}$ and Ho$_{2}$Ti$_{2}$O$_{7}$, $\Delta v/v$ for the transverse mode flattens instead of showing a softening due to the absence of low-temperature spin dynamics\cite{YNakanishi_2011}. In Yb$_{2}$Ti$_{2}$O$_{7}$ and CdCr$_{2}$O$_{4}$, $\Delta v/v$ exhibits sharp anomaly at where the lattice softening terminates, signaling a phase transition: a first-order transition in Yb$_{2}$Ti$_{2}$O$_{7}$ manifesting itself in a pronounced hysteresis, and a magnetodistortive ordering transition in CdCr$_{2}$O$_{4}$ yielding a strong upward jump which accounts for more than 80\% of the sound velocity change\cite{SBhattacharjee_2011}, which is much larger than ($\sim 15 \%$) that of \przro.

\section*{Visualization of the non-Kramers doublet wavefunctions under strain and magnetic fields}
To visualize the non-Kramers doublet wavefunctions in the virtual states due to their coupling to the strain, we take the following approach by adding the effects of static strain and magnetic fields to the CEF Hamiltonian. In our actual samples of \przro, we do not expect any static strain or internal magnetic field.
The wavefunctions of non-Kramers doublet in Figs. 1{a} and 1{b} and Extended Data Fig. 5 are depicted by diagonalizing the respective CEF Hamiltonian with quadrupolar-strain coupling and Zeeman coupling derived for a single tetrahedron from Eq. 4 and Eq. 7 in Supplementary Information: 

\begin{align}
H=H_{\rm CEF}-\lambda S_x\varepsilon_x - S_z g\mu_BH_z
\label{HCEF-Sxepsilon}
\end{align}

\begin{align}
H=H_{\rm CEF}-\lambda S_y\varepsilon_y - S_z g\mu_BH_z
\label{HCEF-Syepsilon}
\end{align}

Here, $\lambda$, $\varepsilon$ and $g\mu_BH_z$ are the linear magnetoelastic constant, elastic strain, and Zeeman field, respectively and treated as constants. In Fig. 1{a} of the main text, we set $H_z=0$. The eigenstate corresponding to the smallest eigenvalue is energetically favorable and is selected physically. The top two states are depicted as the ground states stabilized by the doublet splitting due to the strain along local $x$ and $y$ directions, respectively (Eqs. \ref{HCEF-Sxepsilon}, \ref{HCEF-Syepsilon}), having the gap size of $\Delta \sim 5.7$~ K. The bottom object is obtained by diagonalizing CEF Hamiltonian $H=H_{\rm CEF}$. The blue-to-red gradation represents magnetization. In Fig. 1{b} of the main text, the wavefunctions of a single tetrahedron under a $E_{\rm g}$ strain composing of local $x$ distortions (Eq. \ref{HCEF-Sxepsilon}) are shown. The gap size is $\Delta \sim 5.4$~ K. In Extended Data Fig. 5, we show the wavefunctions of the non-Kramers doublet with increasing local distortions along $x$ direction (Eq. \ref{HCEF-Sxepsilon}).

\section*{Specific heat data for supporting a dynamical ground state}
The specific heat $C_{\rm P}$ in the insulating \przro{} consists of four contributions: the magnetic specific heat $C_{\rm M}$, the lattice specific heat $C_{\rm L}$, the crystal electric field (CEF) contribution from the first excited state $C_{\rm CEF}$, and the nuclear contribution $C_{\rm N}$ from the Pr nucleus whose quantum number $I=5/2$. $C_{\rm L}$ and $C_{\rm CEF}$ shown as brown and blue lines respectively in Extended Data Fig. 6 are taken from Ref. \citeonline{KKimura_2013}. We use the same $C_{\rm L}$ and $C_{\rm CEF}$ for all three samples, because $C_{\rm L}$ and $C_{\rm CEF}$ become evident only above $\sim 10$ K and should not affect our conclusion about the low temperature spin-orbital liquid. After subtracting $C_{\rm L}$ and $C_{\rm CEF}$, we obtain the magnetic and the nuclear specific heat $C_{\rm MN}$, defined as $C_{\rm MN}$ $\equiv$ $C_{\rm M}$ $+$ $C_{\rm N}$ $=$ $C_{\rm P}$ $-$ $C_{\rm L}$ $-$ $C_{\rm CEF}$.

As shown in Extended Data Figs. 6{\bf a}-{\bf c}, the temperature dependence of $C_{\rm MN}(T)$ is rather smooth and does not exhibit any sharp anomaly characteristic of an onset of a long-range order. Thus, we once again confirm the absence of phase transitions into any magnetic or orbital ordering for all the samples down to $\sim~80$ mK. This is consistent with the formation of the spin-orbital liquid in \przro{} at low temperatures. Moreover, $C_{\rm MN}(T)$ provides valuable information not only about the sample quality, but also on the fluctuation time scale of Pr’s $4f$ moments, as we discuss in the following paragraphs.

One of the important features in $C_{\rm MN}(T)$ is the upturn below 0.3 K due to the nuclear Schottky anomaly. For the nuclear contribution $C_{\rm N}(T)$, we use the expression for the nuclear Schottky specific heat $C_{\rm Sch}(T)$ with a hyperfine coupled Pr moment $\mu_{\rm hyp}$ (see eqs. (6) and (7) below). Here, $N$ and $k_{\rm B}$ are Avogadro’s number and the Boltzmann constant, respectively. $A_{\rm hf} = 0.078$ T are the hyperfine coupling constant\cite{JKondo_1961}  for $^{141}$Pr. $g_{\rm J} = 4/5$ and $\mu_{\rm hyp}$ are Lande’s $g$-factor and the static Pr$^{3+}$ magnetic dipole moment, respectively, which determine the hyperfine field. In the case where the Pr moments are fully frozen, $\mu_{\rm hyp}= 2.5~\mu_{\rm B}/{\rm Pr^{3+}}$ should generate $C_{\rm Sch}(T)$ peaking at $T_{\rm Sch} = 140$ mK with a height of $\sim 7$ J/K mole-Pr. This is not at all consistent with the data. Instead, we describe our results by using the expression $C_{\rm N}(T)=f \times C_{\rm Sch}(T)$ with $f$ being a dimensionless factor tuning the peak height of $C_{\rm Sch}(T)$ and representing the fraction of Pr sites with dipole moments $\mu_{\rm hyp}$. Here, we note that the size of $\mu_{\rm hyp}$ tunes the peak temperature $T_{\rm Sch}$, as we discuss below.

\begin{equation}
 C_{\rm Sch}=Nk_{\rm B}\frac{\alpha^2}{4I^2}[\frac{1}{{{\rm sinh}^2}(\alpha/2I)}-\frac{(2I+1)^2}{{\rm sinh^2}((2I+1)\alpha/2I)}],
\end{equation}

\begin{equation}
  {\rm with~}  \alpha=A_{\rm hf}(\mu_{\rm hyp}/g_{\rm J})I/k_{\rm B}T.
\end{equation}

At the pure limit with no impurity and distortion, all the Pr sites are supposed to host magnetic dipole moments, and $f$ should be unity, i.e. $f = 1$. In contrast, if disorder and/or impurity effects lift the degeneracy of the ground state doublet of the Pr$^{3+}$ ion, $f$ should decrease from one. In other words, $f$ indicates the strength of the disorder of the sample. The above equations (6) and (7) assume that the gap is homogeneous for all the Pr nuclear moments and are effective for the case where $f \sim 1$. Once disorder is introduced, the gap should have a distribution and $C_{\rm N} (T)$ should be described by a sum of multiple Schottky peaks. Such fitting introduces many parameters / assumptions and would complicate the arguments. However, the peak intensity should always be much suppressed with disorder from the pure limit value of $C_{\rm Sch} (T_{\rm Sch}) \sim 7$ J/K mole-Pr. Thus, phenomenologically we use the above formula (6) and (7) for fitting even when $f$ is found much smaller than 1, i.e. when the disorder plays a significant role. In this way, for the case of $f < 1$, we discuss the fitting results $f$ and $\mu_{\rm hyp}$ as effective averaged parameters in the presence of disorder.

Our fitting shown in Extended Data Figs. 6{\bf a}-{\bf c} yields $f= 0.99\pm~0.02$, $\mu_{\rm hyp}= 1.3\pm~0.1~\mu_{\rm B}$ for sample \#1, $f= 0.50\pm~0.03$, $\mu_{\rm hyp}= 1.4\pm~0.1~\mu_{\rm B}$ for sample \#2 and $f = 0.35\pm~0.03$, $\mu_{\rm hyp}= 0.9\pm~0.1~\mu_{\rm B}$ for sample \#3. The trend of $f$ is consistent with other indicators of the sample quality such as 1) the sharpness of metamagnetism, 2) the linewidth of NQR, and 3) the width of the hump in $C_{\rm M}$, shown in Extended Data Fig. 2. Crucially, sample \#1 appears to be in a clean limit, $f \sim 1$, by this measure, which represents qualitative progress in the sample quality.

The other parameter, $\mu_{\rm {hyp}}$, characterizes the reduced Pr moment due to electronic fluctuations and thus provides evidence for a dynamical ground state. Here we note that the fitting parameter $\mu_{\rm {hyp}}$ should be compared with $\mu_{\rm eff}=2.5\mu_{\rm B}/{\rm Pr^{3+}}$, the local moment size of the Pr$^{3+}$ ion. Both the Curie-Weiss fitting from 0.1 - 10 K and the equation of effective moment in spin ice $\mu_{\rm {eff}} = 12k{_{\rm B}}J_{\rm {eff}} /B_{\rm c}$ consistently lead to a full moment size of $\mu_{\rm eff}=2.5\mu_{\rm B}/{\rm Pr^{3+}}$, with an effective nearest neighbor interaction $2J_{\rm eff} = 1.4$ K from $C_{\rm {MN}}$ ($T_{\rm hump} \sim 1.4~$K for sample \#1) and the metamagnetic critical field $B_{\rm c} = 2.1$~T from the $MH$ curve (Extended Data Fig. 3).

The value of $\mu_{\rm hyp}$ determines the position of the Schottky peak $T_{\rm Sch}$, and now the $C_{\rm N}(T)$ fit to the experimental data yields the peak temperature $T_{\rm Sch}\sim 80$ mK and $\mu_{\rm hyp}\sim 1.3~\mu_{\rm B}/{\rm Pr}^{3+}$ for sample \#1 and \#2, much smaller than $T_{\rm Sch}= 140$ mK corresponding to a full moment size of $\mu_{\rm eff} = 2.5~\mu_{\rm B}/{\rm Pr}^{3+}$. Such a remarkable reduction can be explained by the presence of electronic fluctuations, if their characteristic time scale $\tau$ is comparable to the nuclear spin-lattice relaxation time $T_{\rm 1}$ which governs the thermalization of the hyperfine levels, as found for the case of Tb$_2$Sn$_2$O$_7$\cite{IMirebeau_2005}. When $\tau \gg T_{\rm 1}$, which is the most common case, the hyperfine levels have time to reach thermal equilibrium in the interval between two reversals of the hyperfine Zeeman field. Conversely, when $T_1 \gg \tau$, the hyperfine levels are completely out of equilibrium, and are split due to the hyperfine Zeeman field. For an intermediate range of $T_1 /\tau$, i.e. in the presence of electronic fluctuations, this leads to a reduction factor $1/(1 + 2T_{\rm 1}/\tau)$ of the nuclear Schottky anomaly. This factor should be compared with the experimental reduction proportional to  $(\mu_{\rm hyp}/\mu_{\rm eff})^2 \sim 0.27$, yielding a ratio $T_{\rm 1}/\tau \sim 1$ for \przro. This indicates low temperature fluctuations of Pr$^{3+}$ magnetic and quadrupolar moments. Since sample \#1 has $f \sim 1$, the above arguments hold using equations (6) and (7) without further assumptions, and thus provide another support of the spin-orbital liquid state.

Another important feature of $C_{\rm MN}$ is the broad hump located around $T_{\rm hump} \sim 2$ K. $C_{\rm M}$ was obtained by subtracting a scaled nuclear Schottky anomaly $C_{\rm N}(T)=f \times C_{\rm Sch}(T)$. As the inset of Extended Data Fig. 2{\bf c} shows, the better samples exhibit a narrower width of the hump structure in $C_{\rm M}(T)$. In the clean limit, this hump should be located around the temperature scale of the monopole excitation gap, i.e. $2J_{\rm eff}$. In our case, it should be 1.4 K as we discussed above, and it is indeed the case for sample \#1. On the other hand, disorder may introduce a gap in the ground state doublet, producing singlet states. This could also contribute to the hump structure formation at a higher temperature than $2J_{\rm eff}$. From sample \#3 to sample \#1, the amount of disorder decreases and thus, the hump structure becomes sharper and its peak temperature converges to the scale of $2J_{\rm eff} = 1.4$ K. 

In Extended Data Figs. 6{\bf d}-{\bf f}, the entropies corresponding to $C_{\rm MN}$ and $C_{\rm M}$ are shown, denoted as $S_{\rm MN}$ and $S_{\rm M}$ respectively. For all of the samples, $S_{\rm M}$ approaches the spin ice entropy with purely electronic contribution. We have to note that the interpretation of $C_{\rm M}$ is not unique, because when we subtract a scaled nuclear specific heat $C_{\rm N}$ in order to obtain $C_{\rm M}$, the electronic contribution might be overly subtracted. On the other hand, $S_{\rm MN}$ of sample \#1 approaches the value for a spin ice system with a nuclear contribution of $I=5/2$, which is $R{\rm ln(6)} + S(\rm spin~ice)$. Incidentally, we note that the entropy value for a two-level electronic system with a nuclear contribution of $I=5/2$ should be $R{\rm ln(6)} + R{\rm ln(2)}$. This value places an upper limit that the low temperature entropy of \przro{} can possibly reach.

Furthermore, we would like to note that some evidence of the orbital-lattice dynamics has been obtained through Raman scattering measurements\cite{YXu_2021, YXu_2022}; the presence of vibronic states, with crystal field levels modulated by phonons, has been clarified. Though such observations have been done only down to 14 K, our low temperature specific heat and ultrasound data do not show any transition below 14 K, suggesting that the orbital-lattice dynamics may survive down to the lowest temperatures $\sim15$ mK. Moreover, the pronounced softening of the elastic constant below 15 K (inset of Fig. 4{\bf c} in the main text) indicates strong orbital dynamics through the JT interaction as well.

In summary, the whole set of our thermodynamic data is naturally explained by a spin-orbital liquid in \przro{}.

\section*{Absence of long-range order in the high-field state}
We have shown, in the main text, that no anomalies are observed in all of the field sweep measurements under high fields ($B>B_{\rm c}$): magnetostriction $\Delta L/L_0 (B)$ (Fig. 2{\bf d}), magnetization $M(B)$ (Fig. 2{\bf a}, Extended Data Fig. 4), and dielectric constant $\varepsilon_{\rm 1}(B)$ (Fig. 4{\bf a}). However, in order to exclude the possibility of a phase boundary at constant $T_{\rm c}$ for a range of fields (so that it would hardly be intersected by a field scan under a fixed temperature), we have also executed temperature scans at $B = 3$ T, $0.1$ K $< T < 0.8$ K, and $B = 5$ T, $0.15$ K $< T <$ 0.8 K of the magnetization $M(T)$ and thermal expansion $\Delta L/L_0 (T)$ using sample \#1. Clearly, $M(T)$ and $\Delta L/L_0 (T)$ under $B = 3$ and $5$ T in Extended Data Fig. 7 show no anomalies, indicating that no phase transition exists as a function of temperature. This further supports the presence of a "liquid-gas" metamagnetic transition.

\clearpage

\newpage
\begin{figure}[ht]
 \begin{center}
  \includegraphics [keepaspectratio,scale=0.08]  {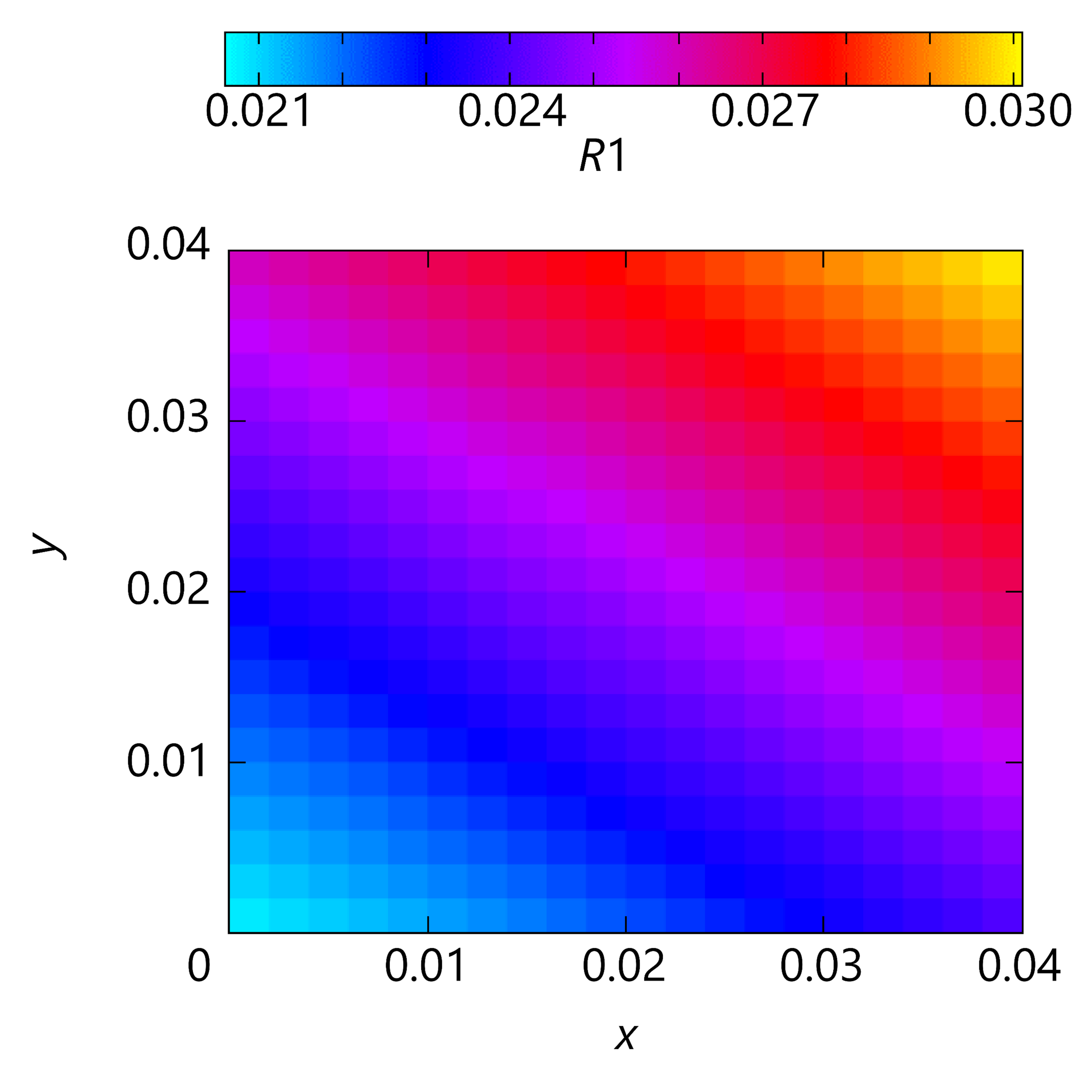}
\end{center}
\end{figure}
 \normalsize{{\bf Extended Data Figure 1 $|$ Crystal structure analysis by single crystal synchrotron X-ray diffraction of \przro.} Contour plot of the reliability factor $R1$ as a function of $x$ and $y$ in (Pr$_{1-x}$Zr$_x$)$_2$(Zr$_{1-y}$Pr$_y$)$_2$O$_7$ is shown.
   }
 \label{Fig:FigS1}

\clearpage
\begin{figure}[ht]
 \begin{center}
   \includegraphics [keepaspectratio,scale=0.85]{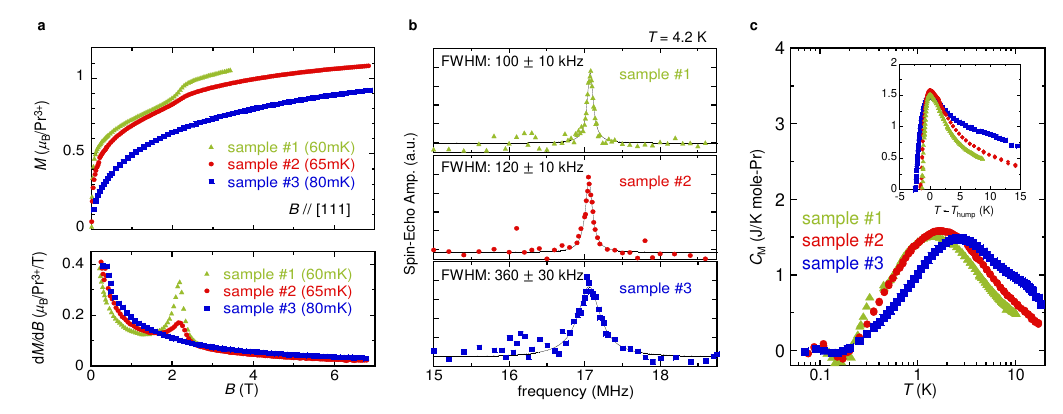}
 \end{center}
 \end{figure}
\normalsize{{\bf Extended Data Figure 2 $|$ Sample quality dependence of physical properties of \przro.}
{\bf a}, Magnetic field ($B$) dependence of the magnetization measured along the crystallographic [111] axis and its $B$-derivative for three samples (sample \#1, sample \#2, and sample \#3) taken from different single crystalline rods (rod 1, rod 2, and rod 3). Measurement temperatures are also indicated. {\bf b}, NQR spectra and Lorentzian fits for the three samples measured at 4.2 K. Sample \#1 and sample \#2 that exhibit the metamagnetism produce sharper NQR spectra (smaller FWHM values as shown in each panel) than sample \#3 that does not show any metamagnetism. {\bf c}, Temperature ($T$) dependence of the magnetic specific heat $C_{\rm M}$ for three samples of different quality. $C_{\rm M}$ is obtained by subtracting $C_{\rm L}$, $C_{\rm CEF}$ and $C_{\rm N}$ from $C_{\rm P}$ (See Extended Data Fig. 6). The data of sample \#3 is taken from Ref. \citeonline{KKimura_2013}. The inset shows $C_{\rm M}$ with respect to $T-T_{\rm hump}$(K) so that the hump is centered at 0 K. $T_{\rm hump}$ is $\sim 1.4$ K, $\sim 1.7$ K, $\sim 2.6$ K for sample \#1, \#2, \#3, respectively. It is easily seen that the best sample exhibits the narrowest hump structure.}
\label{Fig:FigS2}

\clearpage
\begin{figure}[ht]
 \begin{center}
  \includegraphics [keepaspectratio,scale=0.4] {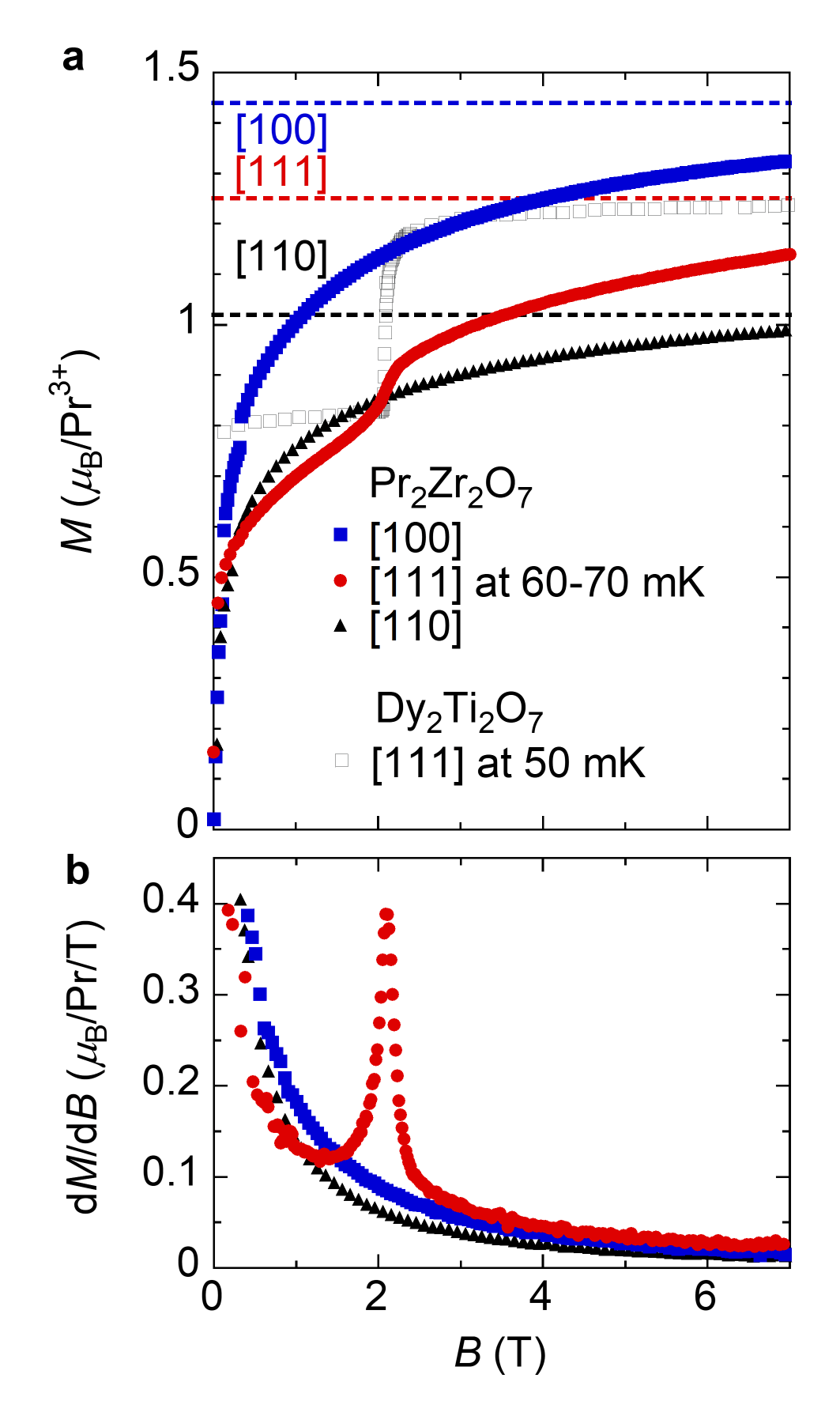}
  \end{center}
\end{figure}
  \normalsize{{\bf Extended Data Figure 3 $|$  Strongly anisotropic magnetization curve of \przro.}  {\bf a}, Magnetization ($M$) measured under field ($B$) along the crystallographic [100], [110], and [111] axes at $T= 65(5)$~mK. Dashed lines denote the saturation $M$ along each axis estimated using the effective moment ($\mu_\text{eff}$ $\sim$ 2.5 $\mu_\text{B}$) deduced from the Curie-Weiss fit. The magnetization curve for Dy$_2$Ti$_2$O$_7$ at 50~mK, adapted from Ref. \citeonline{TSakakibara_2003}, is also shown. $M$ and $B$ for Dy$_2$Ti$_2$O$_7$ are scaled to those for Pr$_2$Zr$_2$O$_7$ with respect to the value of $\mu_\text{eff}$ ($\sim$ 2.5 $\mu_\text{B}$ for Pr$^{3+}$ and $\sim$ 10 $\mu_\text{B}$ for Dy$^{3+}$) and the metamagnetic field \textit{$B_\text{c}$} ($\sim$ 2.2 T for \przro{} and $\sim$ 0.9 T for Dy$_2$Ti$_2$O$_7$), respectively. {\bf b}, $B$ dependence of the field derivative of $M$ in ({\bf a}).
   }
\label{Fig:FigS3}

\clearpage
\begin{figure}[ht]
 \begin{center}
  \includegraphics [keepaspectratio, scale=0.4]  {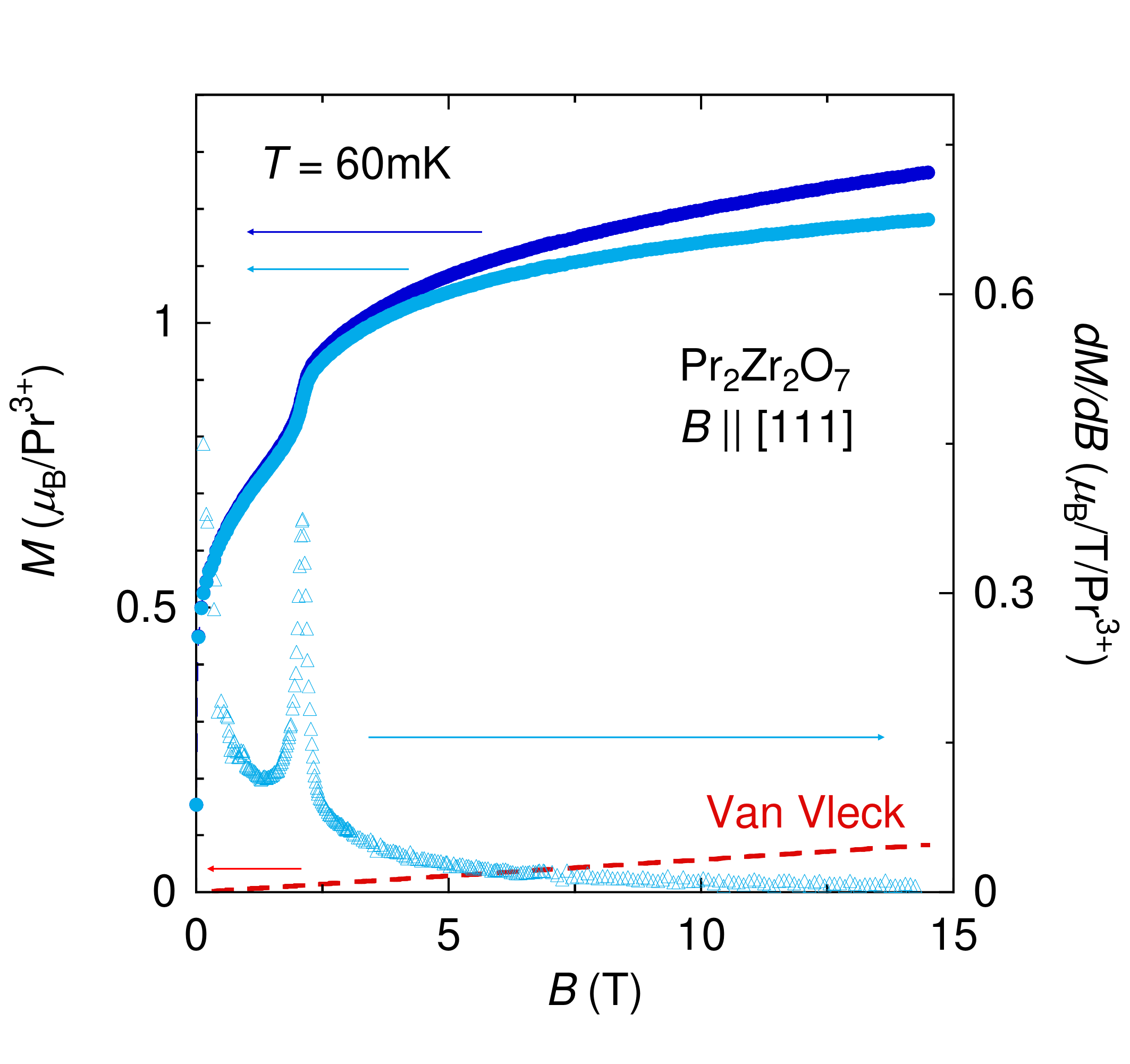}
\end{center}
\end{figure}
   \normalsize{{\bf Extended Data Figure 4 $|$ Van Vleck and other contributions to magnetization $M$ of \przro.}
 $M$ (left axis) and its susceptibility d$M$/d$B$ (right axis) of \przro{} obtained at $T=60$~mK under $B$ $\parallel$ [111]. The Van Vleck term (red dashed line), calculated from the CEF scheme obtained from the neutron scattering results in Ref. \citeonline{KKimura_2013}, is subtracted from the experimental $M$ (left axis, dark blue circles). The result is shown by the light blue circles. Magnetic susceptibility d$M$/d$B$ (right axis) corresponding to the subtracted data is shown by the open triangles.}
\label{Fig:FigS4}

\clearpage
\begin{figure}[ht]
 \begin{center}
  \includegraphics [keepaspectratio, scale=0.5]  {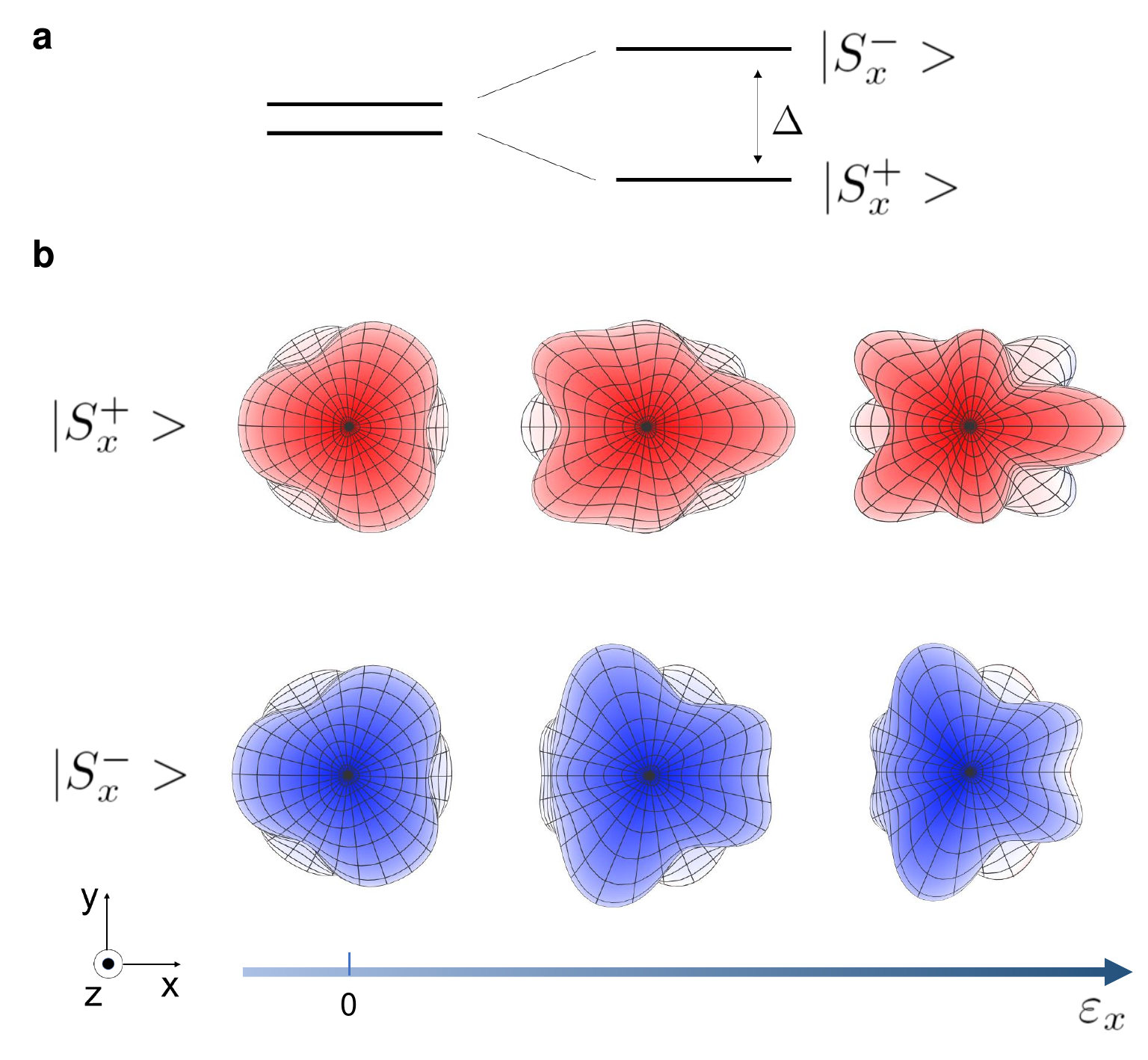}
\end{center}
\end{figure}
   \normalsize{{\bf Extended Data Figure 5 $|$ Splitting of non-Kramers ground doublet due to the linear coupling between transverse quadrupolar component $S_x$ and elastic strain $\varepsilon_x$ in magnetic field $H_z$.}
{\bf a}, Quadrupolar-strain coupling lifts the degeneracy of the ground state doublet by opening a gap of $\Delta$. In this case, $\ket{S_x^+}$ state is energetically more favorable and physically selected. {\bf b}, Evolution of the non-Kramers doublet with increasing elastic strain $\varepsilon_x$ by distorting $D_{3d}$ CEF under a fixed strength of magnetic field $H_z$. $\ket{S_x^+}$ state is stretched along the local $x$ direction and hence, energetically more favorable in this case. Each three wavefunctions of $\ket{S_x^-}$ (top) and $\ket{S_x^+}$ (bottom) states correspond to the doublet gap of $\Delta$ $\sim 0$~K (Left), $\sim 1.3$~K (middle), $\sim 5.4$~K (Right). It is important to note that in real crystals of \przro, there is no static strain or internal magnetic field. These pictures are only for an illustrative purpose.}
\label{Fig:FigS5}

\clearpage
\begin{figure}[ht]
 \begin{center}
  \includegraphics [keepaspectratio, scale=0.45]  { 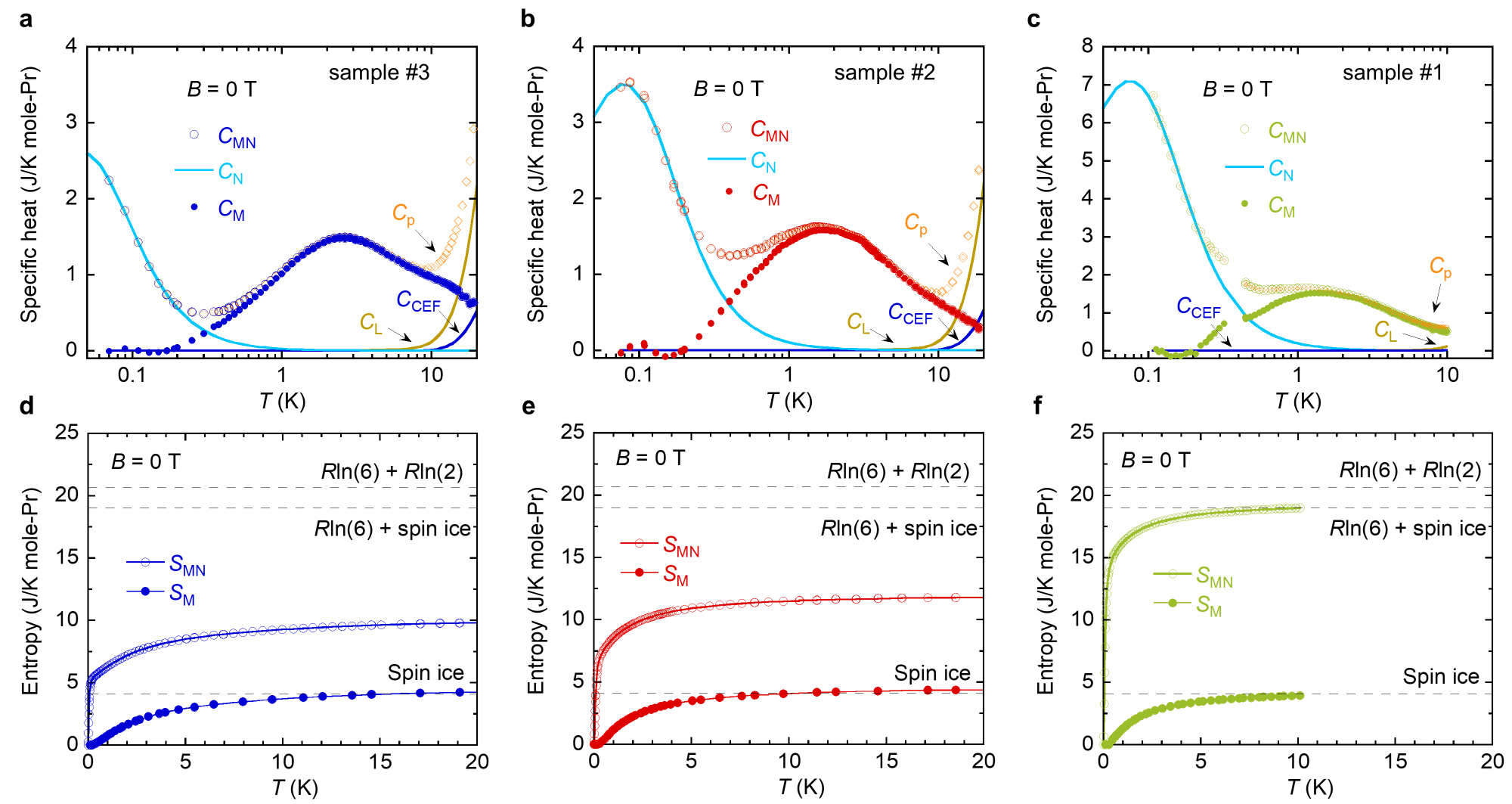}
\end{center}
\end{figure}
   \normalsize{   {\bf Extended Data Figure 6 $|$ Temperature ($T$) dependence of the specific heat for three \przro{} samples of different quality.}}  {\bf a, b, c}, $T$ dependence of the magnetic and nuclear part of the specific heat $C_{\rm MN}$ (open circles) for three \przro{} samples of different quality after subtracting lattice (brown line) and CEF (dark blue line) contributions from the measured specific heat $C_{\rm p}$ (open rhombus) in zero field (see Methods for details). $C_{\rm MN}$ is defined as $C_{\rm MN}$ $\equiv$ $C_{\rm M}$ $+$ $C_{\rm N}$ $=$ $C_{\rm P}$ $-$ $C_{\rm L}$ $-$ $C_{\rm CEF}$. $C_{\rm M}$ is the magnetic specific heat (solid circle). $C_{\rm N}$ is the Schottky-like specific heat that fits $C_{\rm MN}$ below $T \sim 0.2$ K. A refined estimate $C_{\rm M} = C_{\rm MN}- C_{\rm N}$ was obtained by subtracting a scaled nuclear Schottky-like anomaly (cyan line). {\bf d, e, f}, $T$ dependence of the corresponding entropies obtained through integration from absolute zero. The fitting results $C_{\rm N}$ is used for the experimentally inaccessible temperature range in order to perform the integration. Open circles denote the magnetic and nuclear entropy $S_{\rm MN}$, while the solid circles denote the magnetic entropy $S_{\rm M}$. The three horizontal dashed black lines denote $\Delta S$ for a spin ice system, a spin ice system with a nuclear contribution of $I= 5/2$, and a two-level electronic system with a nuclear contribution of $I= 5/2$, respectively.

\label{Fig:FigS6}

\clearpage
\begin{figure}[ht]
 \begin{center}
  \includegraphics [keepaspectratio, scale=0.5]  {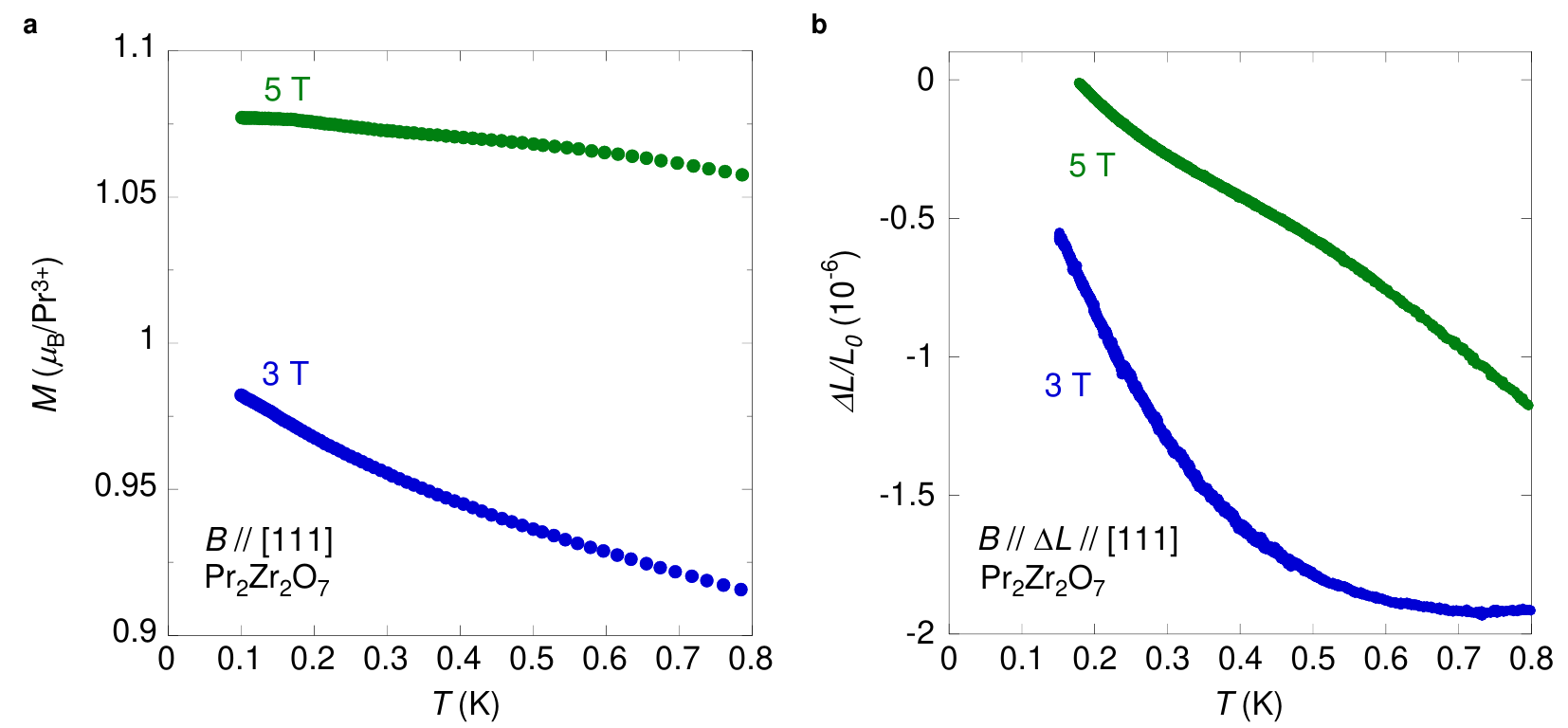}
\end{center}
\end{figure}
   \normalsize{
   {\bf Extended Data Figure 7 $|$ Temperature ($T$) dependence of the magnetization $M$ and the thermal expansion $\Delta L/L_0$ at high fields for \przro.}} {\bf a, b,} $T$ dependence of {\bf (a)} $M$ and {\bf (b)} longitudinal $\Delta L/L_0$ at $B=3$ and $5$ T, where $B$ is applied along the [111] direction. $\Delta L/L_0$ has a constant shift along the $y$ axis for clarity.
\label{Fig:FigS7}

\newpage
\begin{table}[!ht]
\begin{flushleft}
\normalsize{
\textbf{Extended Data Table 1 $|$ Crystallographic parameters for \przro{} at 20 K.}}
\end{flushleft}
\begin{center}
  \begin{tabular}{cc}
  \hline
    & \przro \\
   \hline \hline

 \textbf{Crystal data} &	\\
Crystal system &	Cubic\\
Space group	& $Fd$$\bar{3}$$m$ \\
$a$ (\AA)	&10.7106(1)\\
                   \\	
\textbf{Data collection}&	\\
Resolution (\AA)	&$d$ \verb|>| 0.25\\
R$_{merge}$ (\%)	& 4.03\\
Completeness (\%)	& 100\\
Redundancy	&23.4\\
	\\
 \textbf{Refinement}&	\\
\# of total reflections	&48927\\
\# of unique reflections	&2083\\
R1(4$\sigma$ cut) (\%)	&1.97\\
R1(all) (\%)	&5.07\\
   \hline
  \end{tabular}
  \end{center}
\end{table}
   \label{table:synchrotron}

\newpage
\begin{table}[!ht]
\begin{flushleft}
\normalsize{
\textbf{Extended Data Table 2 $|$ Atomic positions for \przro{} at 20 K.}}
\end{flushleft}
\begin{center}
  \begin{tabular}{ccccccc}
   \hline  \hline
 \przro{} &Wyckoff site &x&y&z&SOF&	Ueq\\
 \hline
Pr&	16d&	1/2&	1/2&	1/2&	1&	0.00158(1)\\
Zr&	16c&	0&	0&	0&	0.997(1)&	0.00145(1)\\
O1&	48f	&0.33394(4)	&1/8	&1/8	&1&	0.00380(4)\\
O2&	8b&	3/8&	3/8&	3/8&	1&	0.00328(8)\\

   \hline \hline
  \end{tabular}
   \label{table:synchrotron2}
\end{center}
\end{table}

\begin{table}[!ht]
\begin{flushleft}
\normalsize{
\textbf{Extended Data Table 3 $|$ Sample dependence of Curie-Weiss temperature $T_\theta$ and metamagnetic behavior in \przro.}}
\end{flushleft}
\begin{center}
\scalebox{1}{
  \begin{tabular}{lcc}
   \hline
   Samples & \textit{T$_\theta$} (K) & Metamagnetism \\
   \hline \hline
   
   sample \#1    & -0.05  & Observed at 60 mK\\
   sample \#2    & -0.4   & Observed at 65 mK\\
   sample \#3\cite{KKimura_2013}    & -1.4   & Not observed at 80 mK\\
   Y. Tokiwa \textit{et al}., (2018)\cite{YTokiwa_2018} & -0.05 & Data not available\\
   K. Matsuhira \textit{et al}., (2009)\cite{KMatsuhira_2009} & -0.55   & Data not available\\
   S. Petit \textit{et al}., (2016)\cite{SPetit_2016} & -0.79  & Not observed at 90 mK\\
   J-J. Wen \textit{et al}., (2016)\cite{JJWen_2017} & -1.0 & Data not available\\
   M. C. Hatnean \textit{et al}., (2014)\cite{MCHatnean_2014} & -2.5   & Not observed at 1.4 K\\
   \hline
  \end{tabular}
}
\end{center}
\end{table}
 \label{table:CurieWeiss}

\newpage
\begin{addendum}
\item[Data Availability]
Source data that support the findings of this study are provided with this paper. All other data that support the plots within this paper are available from the corresponding authors upon reasonable request. 
\end{addendum}
\end{methods}

\clearpage

{\Large \bf \noindent Supplementary Information for Theoretical Methods} 

\author{\noindent
Nan~Tang$^{1,2\dagger}$, 
Yulia~Gritsenko$^{3,4\dagger}$, 
Kenta~Kimura$^{2,5\dagger}$,
Subhro~Bhattacharjee$^{6}$,
Akito~Sakai$^{1,2}$, 
Mingxuan~Fu$^{1,2}$,
Hikaru~Takeda$^{2}$, 
Huiyuan~Man$^{2,7}$,
Kento~Sugawara$^{8,9}$,
Yosuke~Matsumoto$^{2,10}$,
Yasuyuki~Shimura$^{2,11}$,
Jiajia~Wen$^{7,12}$,
Collin~Broholm$^{7}$,
Hiroshi~Sawa$^{8}$,
Masashi~Takigawa$^{2}$, 
Toshiro~Sakakibara$^{2}$,
Sergei~Zherlitsyn$^{4}$,
Joachim~Wosnitza$^{3,4}$,
Roderich~Moessner$^{13}$, 
Satoru~Nakatsuji$^{1,2,7,14,*}$
}

\maketitle

\begin{affiliations}
\item Department of Physics, University of Tokyo, Tokyo 113-0033, Japan

\item Institute for Solid State Physics (ISSP), University of Tokyo, Kashiwa, Chiba 277-8581, Japan

\item Institut f\"ur Festk\"orper- und Materialphysik, Technische Universit\"at Dresden, 01062 Dresden, Germany

\item Hochfeld-Magnetlabor Dresden and W\"urzburg-Dresden Cluster of Excellence ct.qmat, Helmholtz-Zentrum Dresden-Rossendorf, 01328 Dresden, Germany

\item Department of Advanced Materials Science, University of Tokyo, Kashiwa, Chiba 277-8561, Japan

\item International Centre for Theoretical Sciences, Tata Institute of Fundamental Research, Bengaluru 560089, India

\item Institute for Quantum Matter and Department of Physics and Astronomy, Johns Hopkins University, Baltimore, Maryland 21218, USA

\item Department of Applied Physics, Nagoya University, Nagoya 464-8603, Japan

\item Synchrotron Radiation Research Center, National Institutes for Quantum Science and Technology, Hyogo 679-5148, Japan

\item Max Planck Institute for Solid State Research, Stuttgart 70569, Germany

\item Department of Quantum Matter, Hiroshima University, Hiroshima 739-8530, Japan

\item Stanford Institute for Materials and Energy Sciences, SLAC National Accelerator Laboratory, CA 94025, USA

\item Max-Planck-Institut f\"{u}r Physik komplexer Systeme, 01187 Dresden, Germany

\item Trans-scale Quantum Science Institute, University of Tokyo, Tokyo  113-0033, Japan

\end{affiliations}

\begin{flushleft} 
$^\dagger$These authors contributed equally to this work.
\end{flushleft}

\newpage
\clearpage
\label{appen_theory}

\section*{1. Microscopics of non-Kramers magnetism}
\paragraph*{Local basis of a non-Kramers doublet:}
The  Pr$^{3+}$ (4$f^2$ and $J_T=4$) ions are located in the $D_{\rm 3d}$ crystal field with an axis parallel to the local [111] direction, resulting in a low energy non-Kramers doublet $|\pm\rangle$ that is well isolated from the first excited state by a CEF gap of $\sim$ 10 meV \cite{KKimura_2013,SPetit_2016}. In the local basis, the doublet is given by ${\bf s}_i=s^x_i\hat x_i+ s^y_i\hat y_i+s^z_i\hat z_i$, where ${s_i}^x$, ${s_i}^y$, ${s_i}^z$ are the pseudospin component along $\hat x_i, \hat y_i$ and $\hat z_i$. The non-Kramers doublet transform under time-reversal operation as
\begin{align}
\{s^x_i,s^y_i,s^z_i\}\rightarrow \{s^x_i, s^y_i,-s^z_i\}.
\label{eq_trsym}
\end{align}
The longitudinal (transverse) spin component(s), $s_i^z$ $(s_i^x, s_i^y)$ arise from the projection of dipole (quadrupole) operators of the underlying ${\bf J}$ moments to the ground-state doublet. 

\paragraph*{Spin Hamiltonian:} 
The symmetry allowed nearest neighbour spin Hamiltonian is given by\cite{SBLee_2012}
\begin{equation}
H_s=\sum_{\langle ij\rangle}\left[J_{zz}s_i^zs_j^z+J_\pm(s^+_is^-_j+s^-_is^+_j)\right.+J_{\pm\pm}(\gamma_{ij}s^+_is^+_j+\gamma_{ij}^*s^-_is^-_j)],
\label{eq_ham_s}
\end{equation}
where $J_{zz}$ and $J_\pm$ are Ising and XY-like spin couplings, respectively. The $J_{\pm\pm}$ term comprises a bond-dependent phase factor $\gamma_{ij}=1,\omega,\omega^2$ that cannot be gauged away except for an overall sign.

\paragraph*{Coupling of the pseudospins with the lattice vibrations:}
To capture the physics of spin-phonon coupling in \przro{},  we introduce the elastic modes of a single tetrahedron-- the basic unit of the pyrochlore lattice. The six vibration modes of the tetrahedral group are: singlet ($\varepsilon_A$), doublet ($\boldsymbol\varepsilon_E\equiv(\varepsilon_E^{(1)},\varepsilon_E^{(2)})$) and triplet ($\boldsymbol\varepsilon_T\equiv(\varepsilon_T^{(1)},\varepsilon_T^{(2)},\varepsilon_T^{(3)})$).

A non-Kramers system features primarily two types of spin-lattice couplings-- (a) linear, and, (2) quadratic in the pseudospins. To derive the form of these couplings for a single tetrahedron level, we use the irreducible representations of the tetrahedral group, $T_d$, as well as time reversal symmetry given in Table \ref{tab_irreps}.
\begin{table*}[ht]
\caption{Linear irreducible representations of the spins of a single up tetrahedron.}
\centering
\begin{tabular}{|c|c|}\hline
 & {\bf Expression in terms of the spins} \\ \hline
\underline{Dipole Singlet} & \\
$m_{A}$ & $(s_1^z+s_2^z+s^z_3+s^z_4)/2$ \\ 
\hline
 \underline{Dipole triplet} & \\
$m_{T}^{(1)}$ & $(s_1^z+s_2^z-s_3^z-s_4^z)/2 \sqrt{3}$ \\ 
$m_{T}^{(2)}$ & $(s_1^z-s_2^z+s_3^z-s_4^z)/2 \sqrt{3}$ \\
$m_{T}^{(3)}$ & $(s_1^z-s_2^z-s_3^z+s_4^z)/2 \sqrt{3}$ \\ 
 \hline\hline
\underline{Quadrupole doublet} &\\
$Q_{E}^{(1)}$ & $(s_1^x+s_2^x+s_3^x+s_4^x)/2$ \\
$Q_{E}^{(2)}$ & $(s_1^y+s_2^y+s_3^y+s_4^y)/2$ \\
\hline
\underline{Quadrupole Triplet-1}&\\
$Q_{T_1}^{(1)}$ & $ \sqrt{3/2} (-s_1^x-s_2^x+s_3^x+s_4^x)$ \\
$Q_{T_1}^{(2)}$ &$(\sqrt{3} s_1^x-3 s_1^y-\sqrt{3} s_2^x+3 s_2^y+\sqrt{3}
   s_3^x-3 s_3^y-\sqrt{3} s_4^x+3 s_4^y)/6 \sqrt{2}$  \\
$Q_{T_1}^{(3)}$ & $(\sqrt{3} s_1^x+3 s_1^y-\sqrt{3} s_2^x-3 s_2^y-\sqrt{3}
   s_3^x-3 s_3^y+\sqrt{3} s_4^x+3 s_4^y)/{6 \sqrt{2}}$ \\ 
    \hline
\underline{Quadrupole Triplet-2} &\\
$Q_{T_2}^{(1)}$ & $(-s_1^y-s_2^y+s_3^y+s_4^y)/2$ \\
$Q_{T_2}^{(2)}$ & $\left(\sqrt{3} s_1^x+s_1^y-\sqrt{3} s_2^x-s_2^y+\sqrt{3}
   s_3^x+s_3^y-\sqrt{3} s_4^x-s_4^y\right)/4$ \\
$Q_{T_2}^{(3)}$ & $\left(-\sqrt{3} s_1^x+s_1^y+\sqrt{3}
   s_2^x-s_2^y+\sqrt{3} s_3^x-s_3^y-\sqrt{3}s_4^x+s_4^y\right)/4$ \\ \hline
\end{tabular}

\label{tab_irreps}
\end{table*}

Therefore the spin-lattice coupling Hamiltonian is  given by
\begin{align}
H_{\rm S-L}=H^Q_{\rm sl}+H_M^{sl}+\tilde H^{Q}_{sl}.
\label{eq_spin_lattice}
\end{align}

\underline{\it Linear magneto-elastic coupling:} The linear coupling between the transverse component of the pseudospins and the lattice vibration is given by 
\begin{align}
H^Q_{\rm sl}=\sum_{\boxtimes}\left(\lambda_E~\boldsymbol{\varepsilon}_E \cdot{\bf Q}_E+\lambda_{T}\boldsymbol{\varepsilon}_{T}\cdot{\bf Q}_{T}\right),
\label{eq_spin_lattice_2}
\end{align}
where ${\bf Q}_E$ and ${\bf Q}_{T}$ are the corresponding quadrupole modes of the tetrahedron. This term is unique to the non-Kramers systems.

\underline{\it Quadratic magneto-elastic coupling:} The conventional magneto-elastic couplings are obtained from the {spin Hamiltonian\cite{SBhattacharjee_2011} by expanding the exchange couplings as } 
\begin{align}
J_{ij}^{\alpha\beta}=\bar J^{\alpha\beta}_{ij}+\frac{\partial J^{\alpha\beta}_{ij}}{\partial \boldsymbol\varepsilon_{ij}}\cdot\boldsymbol\varepsilon_{ij}+\frac{1}{2}\boldsymbol{\varepsilon}_{ij}\cdot\frac{\partial^2 J^{\alpha\beta}_{ij}}{\partial\boldsymbol\varepsilon_{ij}\partial\boldsymbol\varepsilon_{kl}}\cdot\boldsymbol\varepsilon_{kl}.
\label{eq_exp}
\end{align}
This leads to the two terms $H_M^{sl}$ and $\tilde H^{Q}_{sl}$ in Eq.~\ref{eq_spin_lattice}. 

Together, they represent the couplings of the lattice vibrations with the dipole and quadrupole components.

\paragraph*{Coupling of the pseudospins with an external magnetic field: } 
The coupling of the non-Kramers doublet with an external magnetic field is given by
\begin{align}
H_{\rm z}=H^{m}_{\rm z}+H^{Q}_{\rm z}+ H_{\rm z-el}.
\label{eq_single}
\end{align}
 The first term is the usual dipolar coupling
\begin{align}
H_{\rm z}^{m}= -g_{\rm eff}\sum_{i}s^{z}_{i}{\bf h\cdot \hat z_{i}}
&=-2g_{\rm eff}\sum_\boxtimes {\bf h}\cdot {\bf m}_{T}.
\label{eq_bare_zeeman}
\end{align}
The dipole moment is Ising-like, and the Lande $g$-factor is $4/5$ for Pr$_2$Zr$_2$O$_7$. The second term is the coupling of the Zeeman field with the transverse components of the pseudospins-- the quadrupole moments:
\begin{align}
H^Q_{z}=\sum_\boxtimes\left(\tilde{\lambda}_E\boldsymbol{\xi}^E\cdot{\bf Q}^E_\boxtimes +\tilde{\lambda}_T\boldsymbol{\xi}^T\cdot{\bf Q}^T_\boxtimes\right),
\label{eq_qzee}
\end{align}
where ${\boldsymbol{\xi}}^E=(\sqrt{3}(h_x^2-h_y^2),(3h_z^2-h^2))$ and ${\boldsymbol{\xi}}^T=(h_yh_z,h_xh_z,h_xh_y)$. The third term represents the magnetostriction effect, which will take the following form when the perturbation that breaks the local CEF symmetry are sufficiently small compared to the CEF gap. 
\begin{align}
H_{\rm z-el}=-g_{\rm eff}\sum_{i}s^z_i\left[\sum_p\boldsymbol{\Gamma}^{xz}_{ip}\cdot\boldsymbol{\varepsilon}_p\hat x_i+\sum_p\boldsymbol{\Gamma}^{yz}_{ip}\cdot\boldsymbol{\varepsilon}_p\hat y_i\right]\cdot{\bf h} .  
\label{eq_mod_2}
\end{align}
The sum $p$ runs over the irreducible representations of the vibrations $\boldsymbol{\varepsilon}$, and $\boldsymbol{\Gamma}$ represents the complete list of magnetostriction coefficients whose magnitude and sign is material dependent. 

\subsubsection*{2. Low-field magnetoelastic effect renormalises quantum dynamics in \przro{}}

 The linear quadrupole-strain coupling can lead to a substantial renormalization of the spin-exchange energy scales in the spin-Hamiltonian $H_{s}$ (Eq.~\ref{eq_ham_s}), thereby altering the ground-state properties.  For $J_{zz}> J_{\pm}, J_{\pm\pm},\lambda_{E(T)}$, the low-energy states belong to the ice manifold, and the effect of $\lambda_{E(T)}$ is suppressed as it leads to the creation of magnetic monopoles. The linear spin-phonon coupling {Eq.~\ref{eq_spin_lattice_2}} can generate static Jahn-Teller distortion of the tetrahedra $\langle\boldsymbol{\varepsilon}_\boxtimes\rangle\neq 0$ at zero magnetic field, realizing a disorder-mediated QSI in an appropriate parameter regime\cite{LSavary_2017, NMartin_2017}. For the new-generation samples a dynamical Jahn-Teller scenario is more suited. In this case, the dynamical lattice vibrations can be integrated out from Eq.~\ref{eq_spin_lattice_2} to obtain
 \begin{align}
\delta H
&=-\left[\frac{\lambda^2_E}{\Delta_E}+\frac{\lambda_T^2}{8\Delta_T}\right]\sum_{\langle ij\rangle} (s^+_is^-_j+{\rm h.c.}) - \frac{\lambda_T^2}{8\Delta_T}\sum_{\langle ij\rangle}(\gamma_{ij}s^+_is^+_j+\gamma_{ij}^*s^-_is^-_j),
\label{eq_dyn_jt}
\end{align}
which renormalizes the transverse spin exchange (Eq.~\ref{eq_ham_s}). This renormalization can lead to enhanced transverse (quantum) exchanges, possibly stabilizing a multipolar QSI. 

\subsubsection*{3. The phase diagram for the dynamical Jahn-Teller scenario}

At zero magnetic field, once the phonons are integrated out, the Hamiltonian is given by Eq. \ref{eq_ham_s} where the transverse couplings are renormalised via Eq. \ref{eq_dyn_jt} due to the linear magneto-distortive coupling as discussed above. This Hamiltonian is well known to give rise to a quantum spin ice at low temperatures in the limit $J_{zz}\gg J_\pm, J_{\pm\pm}$~\cite{SBLee_2012, CCastelnovo_2012, MJPGingras_2014}. In this theory, the three excitations are an emergent gapped magnetic monopole (energy gap $\Delta_m\sim J_{zz}$), a gapped electric charge (energy gap from perturbative calculations, $\Delta_e\sim J_{\pm}^3/J_{zz}^2$) and a gapless emergent photon. 

For a classical single tetrahedron in a $[111]$ magnetic field, the transition from the ``2-in, 2-out" to the ``3-in, 1-out" state can be obtained by comparing the $J_{zz}$ term in Eq. \ref{eq_ham_s} and the Zeeman term in Eq. \ref{eq_bare_zeeman}. The critical field so obtained is $h_c=\frac{J_{zz}}{2\sqrt{3}g_{eff}}$. The transition is brought about by the condensation of the magnetic monopoles which is easy to see by writing the Ising interactions in terms of the magnetic monopole change $m_A$ (Table \ref{tab_irreps}). However, no symmetries are broken through the transition. 

The above estimates are renormalised by both the transverse exchanges and the spin-lattice coupling. The main effect of the transverse couplings is to induce fluctuations of the Ising moments while the spin-lattice coupling, in addition to renormalising various couplings discussed above, lead to magneto-elastic distortion. While a microscopic calculation requires a full solution of the many-body problem, the well-known symmetry analysis based on soft-spin (accounting for the fluctuations) Landau-Ginzburg theory coupled with the elastic modes, provides a satisfactory description of the underlying mechanisms for the magnetodistortive transition in terms of phenomenological parameters of the long-wavelength theory. This is presented below.

\begin{figure}[ht]
    \centering
    \includegraphics[scale=0.5]{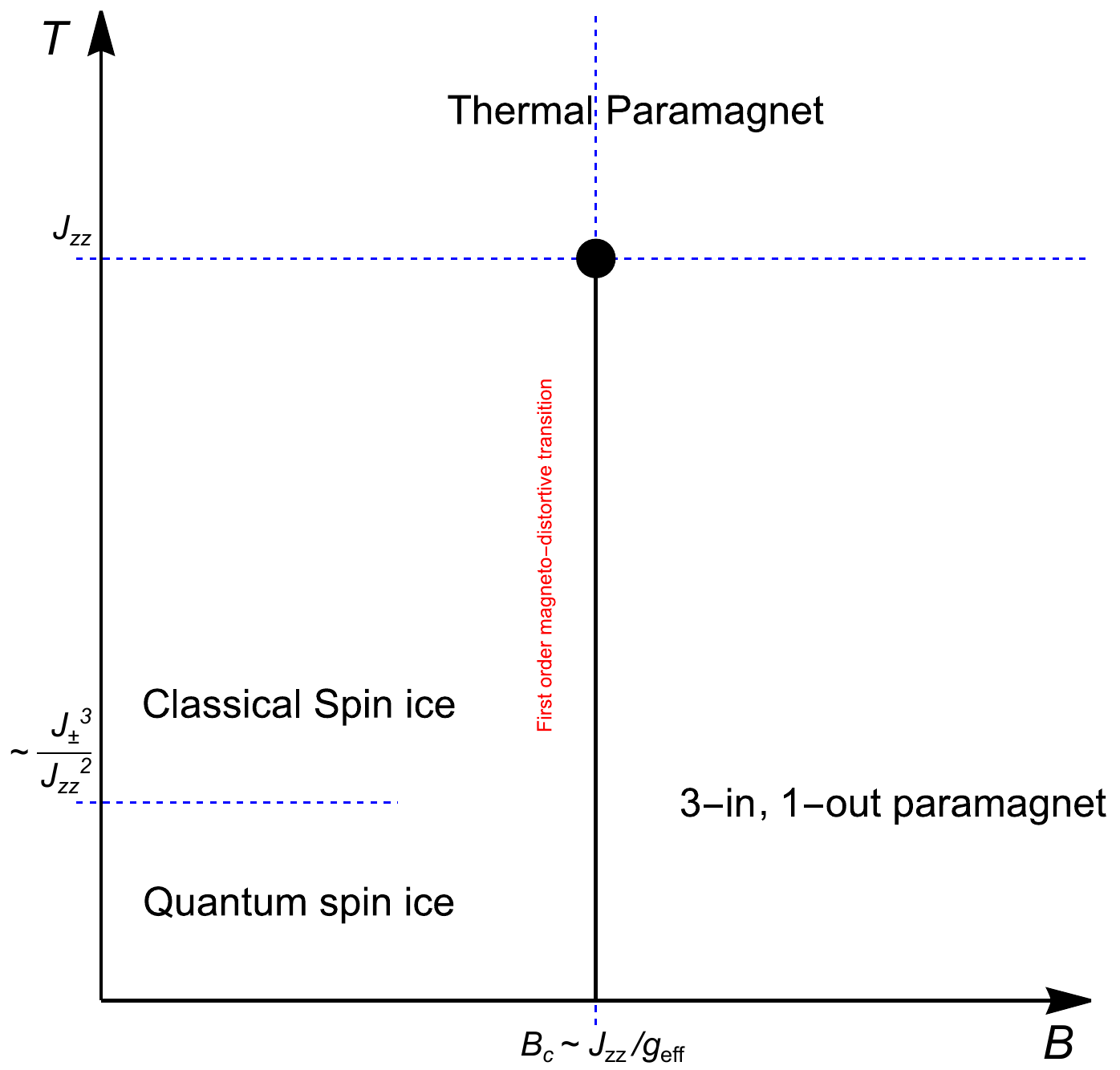}
    \caption{Schematic theoretical phase diagram. The blue dashed lines denote crossovers while the black line denotes the first-order transition ending at a critical end-point.}
    \label{fig_theorypd}
\end{figure}

Turning to finite temperature, the quantum spin ice gives way to a thermal cooperative magnet (the classical spin ice) via a crossover.\cite{banks1979finite} This happens due to the proliferation of the electric charges which, within perturbative regime, takes place at $T\sim \Delta_e/k_B$. Due to the spin-phonon coupling, this energy-scale is enhanced as shown in Eq. \ref{eq_dyn_jt}. The first-order magnetodistortive transition at finite field, on the other hand, is expected to survive within the ice manifold and thus end at a critical end-point at $T\sim J_{zz}$. This leads to the schematic phase diagram as shown in Fig. \ref{fig_theorypd}. In the material, the above energy-scales are expected to be further dressed by fluctuations and further smaller interactions, but has a similar structure as given in the experimental phase diagram (See Fig. 1{\bf c} in the main text).

To capture the effects due to transverse fluctuations as well as the spin-lattice coupling in the above phase diagram, we now resort to a Landau-Ginzburg theory whose main features are presented in the following sections.


\subsubsection*{4. The Landau-Ginzburg (LG) theory of the magnetoelastic coupling}

The mean field LG free energy density receives various contributions from the dipole, quadrupole and the elastic parts and is given by
\begin{align}
\mathcal{F}=\mathcal{F}_m+\mathcal{F}_Q+\mathcal{F}_{mQ}+\mathcal{F}_{elastic}+\mathcal{F}_{\rm sl}+\mathcal{F}_{\rm z}+\mathcal{F}_{\rm str}
\label{eq_landau_free}
\end{align}

\underline{\it Dipole free energy} : $\mathcal{F}_m$ is the free energy contribution of the dipoles and is given by \begin{align}
\mathcal{F}_m=&\left[\frac{r_{m_{A}}}{2}m_{A}^2+\frac{u_{m_{A}}}{4}m_{A}^4\right]+\left[\frac{r_{m_{T}}}{2}{\bf m}_{T}\cdot{\bf m}_{T}+\frac{u_{m_{T}}}{4}\left({\bf m}_{T}\cdot{\bf m}_{T}\right)^2\right]\nonumber\\
& +m_{A}^2\left[v_m\left({\bf m}_{T}\cdot{\bf m}_{T}\right)+\tilde v_m\left(m_T^{(1)}m_T^{(2)}+m_T^{(2)}m_T^{(3)}+m_T^{(1)}m_T^{(3)}\right)\right].
\label{eq_fm}
\end{align}
 We expect $(v_m+\tilde v_m)<0$ for a [111] Zeeman field, which leads to an expectation value in $m_{T}$. This renormalizes the mass of $m_A$ downward, namely, the magnetic monopole condensation takes place on entry into the "three-in, one-out" phase. 

\underline{Quadrupole free energy}: The quadrupole contribution $\mathcal{F}_Q$ is given by
\begin{align}
\mathcal{F}_Q=&\left[\frac{r_{Q_{E}}}{2}{\bf Q}_{E}\cdot{\bf Q}_{E}+\frac{u_{Q_{E}}}{2}\left({\bf Q}_{E}\cdot{\bf Q}_{E}\right)^2+\frac{v_{Q_E}}{3}\left(Q_{E_1}^3-3Q_{E_1}Q_{E_2}^2\right)\right]\nonumber\\
&+\left[\frac{r_{Q_{T}}}{2}{\bf Q}_{T_1}\cdot{\bf Q}_{T_{1}}+\frac{u_{Q_{T}}}{4}\left({\bf Q}_{T_{1}}\cdot{\bf Q}_{T_{1}}\right)^2+\frac{v_{Q_T}}{3}Q_{T_1}^{(1)}Q_{T_{1}}^{(2)}Q_{T_1}^{(3)}\right]\nonumber\\
&+v_Q\left[\frac{Q_{E}^{(1)}}{\sqrt{3}}\left(2(Q^{(1)}_{T})^2-(Q^{(2)}_{T})^2-(Q^{(3)}_{T})^2\right)+\frac{Q_{E}^{(2)}}{2}\left((Q^{(2)}_{T_{1}})^2-(Q^{(3)}_{T_{1}})^2\right)\right].
\label{eq_landau_quad}
\end{align}
The paramagnetic state is obtained when $r_{Q_E},r_{Q_T}>0$, while $r_{Q_E},r_{Q_T}<0$ yields an antiferroquadrupolar ordered state. 

\underline{\it Dipole-quadrupole interactions}: $\mathcal{F}_{mQ}$ is the coupling between dipoles and quadrupoles 
\begin{align}
\mathcal{F}_{mQ}=&m_{A}^2\left[s_E{\bf Q}_{E}\cdot{\bf Q}_{E}+s_T{\bf Q}_{T_1}\cdot{\bf Q}_{T_{1}}\right]\nonumber\\
&+w_E~\left[\frac{Q_{E}^{(1)}}{\sqrt{3}}\left(2(m^{(1)}_{T})^2-(m^{(2)}_{T})^2-(m^{(3)}_{T})^2\right)+\frac{Q_{E}^{(2)}}{2}\left((m^{(2)}_{T})^2-(m^{(3)}_{T})^2\right)\right]\nonumber\\
&+w_T~\left[Q_{T}^{(1)}\left(m^{(2)}_{T}m^{(3)}_{T}\right)+Q_{T}^{(2)}\left(m^{(1)}_{T}m^{(3)}_{T}\right)+Q_{T}^{(3)}\left(m^{(1)}_{T}m^{(2)}_{T}\right)\right].
\label{eq_landau_dipole_quad}
\end{align}

The above terms are linear in quadrupole and quadratic in dipole fields. The linear coupling between the pseudospins and the elastic modes is particular to the non-Kramers systems and is hence expected to enhance magnetostriction as a more direct feedback. 

\underline{\it Elastic free energy}: For elastic modes the harmonic energy is given by
\begin{align}
\mathcal{F}_{elastic}=\frac{1}{2}\left[c_A\epsilon_A^2+c_E\boldsymbol{\epsilon}_E^2+c_T\boldsymbol{\epsilon}_T^2\right],
\label{eq_cont_elastic}
\end{align}
where $c_A, c_E$ and $c_T$ are elastic moduli of the singlet, doublet and the triplet modes, respectively.

\underline{\it Spin-Lattice coupling:} The contribution from the spin-lattice coupling is given by 
\begin{align}
\mathcal{F}_{sl}=\mathcal{F}_{\epsilon Q}+\mathcal{F}_{m\epsilon},
\end{align}
where $\mathcal{F}_{\epsilon Q}$ is the coupling of the strain with the quadrupoles
\begin{align}
\mathcal{F}_{\epsilon Q}&= \left[\Lambda_E\boldsymbol{\epsilon}_E\cdot{\bf Q}_{E}+\Lambda_T\boldsymbol{\epsilon}_T\cdot{\bf Q}_T\right]\nonumber\\
&+\frac{1}{2}\left[\mu_A\epsilon_A+\tilde\mu_A\epsilon_A^2+\tilde\mu_E\boldsymbol{\epsilon}_E^2+\tilde\mu_T\boldsymbol{\epsilon}_T^2\right] \left[p_3 {\bf Q}_E\cdot{\bf Q}_E+p_4 {\bf Q}_T\cdot{\bf Q}_T\right]\nonumber\\
&+\mu_{ET}\left[\frac{\epsilon_E^{(1)}}{\sqrt{3}}\left[2(Q^{(1)}_{T})^2-(Q^{(2)}_{T})^2-(Q^{(3)}_{T})^2\right]+\frac{\epsilon_{E}^{(2)}}{2}\left[(Q^{(2)}_{T})^2-(Q^{(3)}_{T})^2\right]\right]\nonumber\\
&+\xi_E\left[\epsilon_E^{(1)}\left[(Q_{E}^{(1)})^2-(Q_{E}^{(2)})^2\right]-2\epsilon_E^{(1)}Q_E^{(1)}Q_E^{(2)}\right]\nonumber\\
&+\xi_{T}\left[\epsilon_T^{(1)}Q^{(2)}_{T}Q^{(3)}_{T}+\epsilon_T^{(2)}Q^{(1)}_{T}Q^{(3)}_{T}+\epsilon_T^{(3)}Q^{(1)}_{T}Q^{(2)}_{T}\right]\nonumber\\
&+p_5~\left[\frac{Q_{E}^{(1)}}{\sqrt{3}}\left(2(\epsilon^{(1)}_{T})^2-(\epsilon^{(2)}_{T})^2-(\epsilon^{(3)}_{T})^2\right)+\frac{Q_{E}^{(2)}}{2}\left((\epsilon^{(2)}_{T})^2-(\epsilon^{(3)}_{T})^2\right)\right]\nonumber\\
&+p_6 \left[Q_{T}^{(1)}\left(\epsilon^{(2)}_{T}\epsilon^{(3)}_{T}\right)+Q_{T}^{(2)}\left(\epsilon^{(1)}_{T}\epsilon^{(3)}_{T}\right)+Q_{T}^{(3)}\left(\epsilon^{(1)}_{T}\epsilon^{(2)}_{T}\right)\right].
\label{eq_linear_coupl_LG}
\end{align}
Similarly, $\mathcal{F}_{m\epsilon}$ gives the coupling of the strains to the dipoles
 \begin{align}
\mathcal{F}_{m\epsilon}=&\left[\lambda^M_A \epsilon_A+\nu^M_A\epsilon_A^2+\nu^M_E{\boldsymbol{\epsilon}}_E\cdot{\boldsymbol{\epsilon}}_E+\nu^M_T{\boldsymbol{\epsilon}}_T\cdot{\boldsymbol{\epsilon}}_T\right] \left[p_1 m_{A}^2+p_2 {\bf m}_T\cdot{\bf m}_T \right]\nonumber\\
&+\lambda^M_{E}~\left[\frac{\epsilon_{E_1}}{\sqrt{3}}\left(2(m^{(1)}_{T})^2-(m^{(2)}_{T})^2-(m^{(3)}_{T})^2\right)+\frac{\epsilon_{E_2}}{2}\left((m^{(2)}_{T})^2-(m^{(3)}_{T})^2\right)\right]\nonumber\\
&+\Lambda_{T_2}^M~\left[\epsilon_{T_2}^{(1)}\left(m^{(2)}_{T}m^{(3)}_{T}\right)+\epsilon_{T_2}^{(2)}\left(m^{(1)}_{T}m^{(3)}_{T}\right)+\epsilon_{T_2}^{(3)}\left(m^{(1)}_{T}m^{(2)}_{T}\right)\right].
\label{eq_epsm}
\end{align}
Thus, the magnetic ordering generically leads to a volume change for the first term with coupling $\lambda^M_A\neq 0$ and also renormalizes the elastic moduli due to the various quadratic couplings.

\underline{\it Zeeman energy}: The Zeeman energy for the [111] magnetic field is given by
\begin{align}
\mathcal{F}_{\rm z}=-g~{\bf h}\cdot {\bf m}_{T}+\frac{\tilde{\Lambda}_Th^2}{3}~{\bf Q}_T\cdot\hat{\bf z}_1.
\label{eq_landau_zeeman}
\end{align}

\underline{\it Magnetostriction effect}: The magnetostriction effects are given by
\begin{align}
\mathcal{F}_{\rm str}=&-\frac{g}{4}~~\epsilon_A m^\alpha_{T}\gamma_A^{\alpha\beta}h^\beta-\frac{g}{4}~~m_{A_2}h^\alpha(\boldsymbol{\gamma}^\alpha_{E}\cdot\boldsymbol{\epsilon}_{E})-\frac{g}{4}~~m_{T}^\alpha (\boldsymbol{\bar\gamma}^{\alpha\beta}_{E}\cdot\boldsymbol{\epsilon}_{E}) h^\beta\nonumber\\
&-\frac{g}{4}~~m_{A}h^\alpha(\boldsymbol{\gamma}^\alpha_{T}\cdot\boldsymbol{\epsilon}_{T})-\frac{g}{4}~~m_{T_{1_a}}^\alpha (\boldsymbol{\bar\gamma}^{\alpha\beta}_{T}\cdot\boldsymbol{\epsilon}_{T}) h^\beta.
\label{eq_lg_magnetostriction}
\end{align}
These terms lead to various inter-couplings between the dipolar field and the strain fields in the presence of an external magnetic field.


 \subsubsection*{5. Length change behavior of a multipolar spin ice} 

The linear coupling between the elastic and spin degrees of freedom (Eqs. \ref{eq_linear_coupl_LG} and \ref{eq_epsm}) leads to 
  \begin{align}
  \epsilon_A
 \approx &-\frac{1}{c_A}\left[\frac{\tilde d_Ap_4 \tilde{\Lambda}^2_Th^4}{9r_{Q_T}^2}+\frac{\Lambda_A^Mp_2 g^2h^2}{ r_{m_T}^2}-\frac{g^2h^2}{4r_{m_T}}~~ \hat h^\alpha\gamma_A^{\alpha\beta}\hat h^\beta+\tilde d_Ap_3 {\bf Q}_E\cdot{\bf Q}_E+\Lambda_A^Mp_1 m_{A_2}^2\right]
 \label{eq_strain_a}
  \end{align}
  \begin{align}
  \epsilon_E^a\approx-\frac{1}{c_E}\left[-\frac{g^2h^2}{4r_{m_T}}~~\hat h^\alpha \left({\bar\gamma}^a_E\right)^{\alpha\beta} \hat h^\beta+\Lambda_E{Q}^a_E-\frac{g}{4}~~m_{A_2}h^\alpha~\left(\gamma^a_E\right)^\alpha\right]
  \label{eq_strain_e}
  \end{align}
  \begin{align}
  \epsilon_T^a\approx-\frac{1}{c_T}\left[\frac{\Lambda_T\tilde{\Lambda}_Th^2}{3\sqrt{3}r_{Q_T}}+\Lambda_{T_2}^M\frac{g^2h^2}{\sqrt{3}r_{m_T}^2}-\frac{g^2}{4}~~m_{A_2}h^\alpha\left(\gamma^a_T\right)^\alpha\right].
  \label{eq_strain_t}
  \end{align}
  
The fractional length change along different directions, $\hat n$, are related to these expressions such that \begin{align}
\left(\frac{\Delta L}{L_0}\right)_{\hat n}=\sum_{ij}\epsilon_{ij}n_in_j.
\end{align}
For the  $[111]$ direction this gives
\begin{align}
\frac{\Delta L}{L_0}=&\frac{1}{3}\left[\epsilon_A+2(\epsilon_{T_1}+\epsilon_{T_2}+\epsilon_{T_3})\right]\nonumber\\
=&-\frac{1}{3c_A}\left[\frac{\tilde d_Ap_4 \tilde{\Lambda}^2_Th^4}{9r_{Q_T}^2}+\frac{\Lambda_A^Mp_2 g^2h^2}{ r_{m_T}^2}-\frac{g^2h^2}{4r_{m_T}}~~ \hat h^\alpha\gamma_A^{\alpha\beta}\hat h^\beta\right]-\frac{2}{3c_T}\left[\frac{\Lambda_T\tilde{\Lambda}_Th^2}{\sqrt{3}r_{Q_T}}+\frac{\Lambda_{T_2}^M3g^2h^2}{\sqrt{3}r_{m_T}^2}\right]\nonumber\\
&-\frac{1}{3c_A}\left[\tilde d_Ap_3 {\bf Q}_E\cdot{\bf Q}_E+\Lambda_A^Mp_1 m_{A_2}^2\right]+\frac{2}{3c_T}\left[\frac{g^2}{4}~~m_{A_2}h^\alpha\left(\gamma^1_T+\gamma^2_T+\gamma^3_T\right)^\alpha\right].
\label{eq_deltal111}
\end{align}

 Similar expressions are derived for the $[100]$ and $[110]$ directions. Each expression contains two contributions -- (1) smooth background change, and (2) sharp change generated by the metamagnetic transition where the pseudospin fields gain expectation values. The second contribution is only present for the [111] field direction; thus we expect a smooth field dependence for other field directions, which agrees with the experimental observations (Fig. 2{b}). The background contribution for different field directions are given by
\begin{align}
\left(\frac{\Delta L}{L_0}\right)_{[111], background}&=-A_1 h^2-A_2 h^4-\frac{2T_1}{3}h^2,\nonumber\\
\left(\frac{\Delta L}{L_0}\right)_{[100], background}&=-A_1 h^2-A_2 h^4-(E_1-E_2)h^2,\nonumber\\
\left(\frac{\Delta L}{L_0}\right)_{[110], background}&=-A_1 h^2-A_2 h^4-E_1h^2-T_1h^2.
\label{eq_backgr_deltal}
\end{align}

The temperature-dependent coupling constants $A_1, A_2$, $E_1,E_2$ and $T_1$ determine the sign of the fractional change. $\Delta L/L_0$ also receives contribution from the abrupt change in both the dipole and the quadrupole fields across the first-order metamagnetic transition, which is provided by the following terms
\begin{align}
\delta\left(\frac{\Delta L}{L_0}\right)_{[111]}&=-A_4 \Delta_A^2+2T_4h~\Delta_A,\nonumber\\
\delta\left(\frac{\Delta L}{L_0}\right)_{[100]}&=-A_4 \Delta_A^2-(E_4-\sqrt{3}E_5)h \Delta_A,\nonumber\\
\delta\left(\frac{\Delta L}{L_0}\right)_{[110]}&=-A_4 \Delta_A^2-(E_4-T_4)h \Delta_A,
\label{eq_deltall}
\end{align}

where $A_4, E_4, E_5$ and $T_4$ are temperature dependent LG coupling constants. For the $[111]$ magnetic field,  $\delta\left({\bf Q}_E\cdot{\bf Q}_E\right)=\delta Q_{E}^\alpha=0$  and the jump in $m_A$ across the transition is given by $\delta m_A=\Delta_A$ to the leading order. This contribution has two effects-- (1) produce a jump at the metamagnetic transition, and (2) a linear field dependence above the transition; both contributions are direction dependent.

 \subsubsection*{6. Elastic moduli}
 
The renormalized elastic moduli under a magnetic field are given by
\begin{align}
\tilde c_A&=\left[c_A-\frac{g^2h^2\mathcal{A}^\alpha\mathcal{A}^\alpha}{48 r_{m_T}}\right],\nonumber\\
\tilde c_E^{ab}&=\left[\left(c_E-\frac{\Lambda_E^2}{r_{Q_E}}\right)\delta_{ab}-\frac{g^2h^2(\tilde{\mathcal{E}}^a\tilde{\mathcal{E}}^b)}{48 \tilde r_{m_{A}}}-\frac{g^2h^2({\mathcal{E}}^{a\alpha}{\mathcal{E}}^{b\alpha})}{48 r_{m_{T}}}\right]\nonumber,\\
\tilde c^{ab}_T&=\left[\left(c_T-\frac{\Lambda_T^2}{r_{Q_T}}\right)\delta_{ab}-\frac{g^2h^2(\tilde{\mathcal{T}}^a\tilde{\mathcal{T}}^b)}{48 \tilde r_{m_{A}}}-\frac{g^2h^2({\mathcal{T}}^{a\alpha}{\mathcal{T}}^{b\alpha})}{48 r_{m_{T}}}\right].
\label{eq_elastic_moduli_renorm}
\end{align}

where $\mathcal{A},\mathcal{E}$ and $\mathcal{T}$ are combinations of LG couplings introduced in section 3.
 The sound velocity, $v_s$, and elastic constants are related by $c=\rho v_s^2$, where $\rho$ is the mass density. Thus the renormalization of the elastic moduli directly affects the sound velocity, such that
\begin{align}
\frac{\Delta c}{c}\propto \frac{\delta v}{v}
\end{align}

\subsubsection*{7. Low-field thermal expansion and ultrasound renormalization}

Following Eq.~\ref{eq_landau_free}, we calculate the renormalized elastic moduli and the strain fields as a function of temperature at low fields.

\underline{\it Thermal behaviour of ultrasound}:  In the paramagnetic state, we can integrate out the pseudospin fields to obtain the following renormalization of the three elastic moduli following Ref. \citeonline{SBhattacharjee_2011} and \citeonline{SBhattacharjee_2016}. Explicitly for the doublet mode, we have
\begin{align}
\tilde c_E=&c_E-\frac{1}{T}\left[\Lambda_E^2\langle {\bf Q}_E\cdot{\bf Q}_E\rangle\right]\nonumber\\
&-\frac{(\Lambda^M_E)^2}{2 T}\left[\frac{1}{3}\langle\left(2(m^{(1)}_{T})^2-(m^{(2)}_{T})^2-(m^{(3)}_{T})^2\right)^2\rangle+\frac{1}{4}\langle\left((m^{(2)}_{T})^2-(m^{(3)}_{T})^2\right)^2\rangle\right]\nonumber\\
&+d_E\left(p_3 \langle {\bf Q}_E\cdot{\bf Q}_E\rangle +p_4 \langle {\bf Q}_T\cdot{\bf Q}_T\rangle\right)+\Lambda^M_E\left[p_1 \langle m_{A}^2\rangle +p_2 \langle {\bf m}_T\cdot{\bf m}_T\rangle \right].
\end{align}
We obtain similar expressions for $c_A$ and $c_T$. Focusing on the the doublet mode, the renormalization is given by
\begin{align}
    \Delta c_E=\Delta c_E^Q+\Delta c_E^M,
    \label{eq_cet}
\end{align}
where
\begin{align}
\Delta c^Q_E=\left(d_E p_3-\frac{\Lambda_E^2}{T}\right)\langle{\bf Q}_E\cdot{\bf Q}_E\rangle+d_Ep_4\langle{\bf Q}_T\cdot{\bf Q}_T\rangle\sim (aT-b)\chi_Q(T)
\label{eq_ctq}
\end{align}
is the contribution from the quadrupoles and 
\begin{align}
\Delta c^M_E&=-\frac{(\Lambda^M_E)^2}{2T}\left[\frac{1}{3}\langle\left(2(m^{(1)}_{T})^2-(m^{(2)}_{T})^2-(m^{(3)}_{T})^2\right)^2\rangle+\frac{1}{4}\langle\left((m^{(2)}_{T})^2-(m^{(3)}_{T})^2\right)^2\rangle\right]\nonumber\\
&+\Lambda^M_E\left[p_1 \langle m_{A}^2\rangle +p_2 \langle {\bf m}_T\cdot{\bf m}_T\rangle \right]
\label{eq_ctm}
\end{align}
is the contribution from the dipoles.

\underline{\it Thermal expansion}: At zero magnetic field, the analogues of Eqs. \ref{eq_strain_a}-\ref{eq_strain_t} give
\begin{align}
\epsilon_A=-\frac{1}{c_A}\left[\mu_A\left(p_3\langle {\bf Q}_E\cdot{\bf Q}_E\rangle+p_4\langle {\bf Q}_T\cdot{\bf Q}_T\rangle\right)+\lambda_A^M\left(p_1\langle m_A^2\rangle+p_2\langle {\bf m}_T\cdot{\bf m}_T\rangle\right)\right]
\end{align}
\begin{align}
\epsilon_E^{(1)}=&-\frac{1}{c_E}\left[\Lambda_E\langle{Q}^{(1)}_E\rangle+\frac{\mu_{ET}}{\sqrt{3}}\left[2\langle(Q^{(1)}_{T})^2\rangle-\langle(Q^{(2)}_{T})^2\rangle-\langle(Q^{(3)}_{T})^2\rangle\right]\right]\nonumber\\
&-\frac{1}{c_E}\left[\xi_E\left[\langle(Q_{E}^{(1)})^2\rangle-\langle(Q_{E}^{(2)})^2\rangle\right]\right]-\frac{1}{c_E}\left[\frac{\lambda_E^M}{\sqrt{3}}\left(2\langle(m^{(1)}_{T})^2\rangle-\langle(m^{(2)}_{T})^2\rangle-\langle(m^{(3)}_{T})^2\rangle\right)\right]\\
\epsilon_E^{(2)}=&-\frac{1}{c_E}\left[\Lambda_E\langle{Q}^{(2)}_E\rangle+\frac{\mu_{ET}}{2}\left[\langle(Q^{(2)}_{T})^2\rangle-\langle(Q^{(3)}_{T})^2\rangle\right]+2\xi_E\langle Q_E^{(1)}Q_E^{(2)}\rangle\right]\nonumber\\
&-\frac{1}{c_E}\left[\frac{\lambda_E^M}{2}\left[\langle(m^{(2)}_{T})^2\rangle-\langle(m^{(3)}_{T})^2\rangle\right]\right]
\end{align}
\begin{align}
\boldsymbol\epsilon_T^{(1)}&=-\frac{1}{c_T}\left[\Lambda_T\langle{Q}_T^{(1)}\rangle +\xi_{T}\langle Q^{(2)}_{T}Q^{(3)}_{T}\rangle+\Lambda^M_T\langle m^{(2)}_{T}m^{(3)}_{T}\rangle\right]\\
\boldsymbol\epsilon_T^{(2)}&=-\frac{1}{c_T}\left[\Lambda_T\langle{Q}_T^{(2)}\rangle+\xi_{T}\langle Q^{(1)}_{T}Q^{(3)}_{T}\rangle+\Lambda^M_T\langle m^{(1)}_{T}m^{(3)}_{T}\rangle\right]\\
\boldsymbol\epsilon_T^{(3)}&=-\frac{1}{c_T}\left[\Lambda_T\langle{Q}_T^{(3)}\rangle+\xi_{T}\langle Q^{(1)}_{T}Q^{(2)}_{T}\rangle+\Lambda^M_T\langle m^{(1)}_{T}m^{(2)}_{T}\rangle\right]
\end{align}

In the paramagnetic phase, we can neglect the linear terms in $Q_\alpha$ to get the following expression for the [111] direction, 
\begin{align}
\left[\frac{\Delta L}{L_0}\right]_{[111]}=&\left[\epsilon_A+2(\epsilon_{T_1}+\epsilon_{T_2}+\epsilon_{T_3})\right]/3\\
=&-\frac{1}{3c_A}\left[\mu_A\left(p_3\langle{\bf Q}_E\cdot{\bf Q}_E\rangle+p_4\langle{\bf Q}_T\cdot{\bf Q}_T\rangle\right)+\lambda_A^M\left(p_1\langle m_A^2\rangle+p_2\langle{\bf m}_T\cdot{\bf m}_T\rangle\right)\right]\nonumber\\
&-\frac{2}{3c_T}\left[\xi_{T}\left[\langle Q^{(2)}_{T}Q^{(3)}_{T}\rangle+\langle Q^{(1)}_{T}Q^{(3)}_{T}\rangle+\langle Q^{(1)}_{T}Q^{(2)}_{T}\rangle\right]\right]\nonumber\\
&-\frac{2}{3c_T}\left[\Lambda^M_T\left[\langle m^{(2)}_{T}m^{(3)}_{T}\rangle+\langle m^{(1)}_{T}m^{(3)}_{T}\rangle+\langle m^{(1)}_{T}m^{(2)}_{T}\rangle\right]\right]
\label{eq_deltalvst}
\end{align}

Similar expressions can be obtained for other directions.  
The form of $\Delta L/L_0$ has qualitative similarities with the ultrasound response-- albeit with a different combination of LG couplings. The close resemblance of the experimental data in Figs. 4{c} and 4{d} bears out this theoretical expectation.

\clearpage
\begin{thebibliography}{10}
\expandafter\ifx\csname url\endcsname\relax
  \def\url#1{\texttt{#1}}\fi
\expandafter\ifx\csname urlprefix\endcsname\relax\def\urlprefix{URL }\fi
\providecommand{\bibinfo}[2]{#2}
\providecommand{\eprint}[2][]{\url{#2}}

\bibitem{LBalents_2010}
\bibinfo{author}{Balents, L.}
\newblock \bibinfo{title}{Spin liquids in frustrated magnets}.
\newblock \emph{\bibinfo{journal}{Nature}} \textbf{\bibinfo{volume}{464}},
  \bibinfo{pages}{199--208} (\bibinfo{year}{2010}).
\newblock \urlprefix\url{https://doi.org/10.1038/nature08917}.

\bibitem{MJPGingras_2014}
\bibinfo{author}{Gingras, M. J.~P.} \& \bibinfo{author}{McClarty, P.~A.}
\newblock \bibinfo{title}{Quantum spin ice: a search for gapless quantum spin
  liquids in pyrochlore magnets}.
\newblock \emph{\bibinfo{journal}{Rep. Prog. Phys.}}
  \textbf{\bibinfo{volume}{77}}, \bibinfo{pages}{056501}
  (\bibinfo{year}{2014}).
\newblock \urlprefix\url{https://doi.org/10.1088/0034-4885/77/5/056501}.

\bibitem{YiZhou_2017}
\bibinfo{author}{Zhou, Y.}, \bibinfo{author}{Kanoda, K.} \&
  \bibinfo{author}{Ng, T.-K.}
\newblock \bibinfo{title}{Quantum spin liquid states}.
\newblock \emph{\bibinfo{journal}{Rev. Mod. Phys.}}
  \textbf{\bibinfo{volume}{89}}, \bibinfo{pages}{025003}
  (\bibinfo{year}{2017}).
\newblock
  \urlprefix\url{https://link.aps.org/doi/10.1103/RevModPhys.89.025003}.

\bibitem{HTakagi_2019}
\bibinfo{author}{Takagi, H.}, \bibinfo{author}{Takayama, T.},
  \bibinfo{author}{Jackeli, G.}, \bibinfo{author}{Khaliullin, G.} \&
  \bibinfo{author}{Nagler, S.~E.}
\newblock \bibinfo{title}{Concept and realization of {K}itaev quantum spin
  liquids}.
\newblock \emph{\bibinfo{journal}{Nat. Rev. Phys.}}
  \textbf{\bibinfo{volume}{1}}, \bibinfo{pages}{264--280}
  (\bibinfo{year}{2019}).
\newblock \urlprefix\url{https://doi.org/10.1038/s42254-019-0038-2}.

\bibitem{CBroholm_2020}
\bibinfo{author}{Broholm, C.} \emph{et~al.}
\newblock \bibinfo{title}{Quantum spin liquids}.
\newblock \emph{\bibinfo{journal}{Science}} \textbf{\bibinfo{volume}{367}},
  \bibinfo{pages}{eaay0668} (\bibinfo{year}{2020}).
\newblock
  \urlprefix\url{https://science.sciencemag.org/content/367/6475/eaay0668}.

\bibitem{PSantini_2009}
\bibinfo{author}{Santini, P.} \emph{et~al.}
\newblock \bibinfo{title}{Multipolar interactions in $f$-electron systems: The
  paradigm of actinide dioxides}.
\newblock \emph{\bibinfo{journal}{Rev. Mod. Phys.}}
  \textbf{\bibinfo{volume}{81}}, \bibinfo{pages}{807--863}
  (\bibinfo{year}{2009}).
\newblock \urlprefix\url{https://link.aps.org/doi/10.1103/RevModPhys.81.807}.

\bibitem{AParamekanti_2020}
\bibinfo{author}{Paramekanti, A.}, \bibinfo{author}{Maharaj, D.~D.} \&
  \bibinfo{author}{Gaulin, B.~D.}
\newblock \bibinfo{title}{Octupolar order in $d$-orbital {M}ott insulators}.
\newblock \emph{\bibinfo{journal}{Phys. Rev. B}}
  \textbf{\bibinfo{volume}{101}}, \bibinfo{pages}{054439}
  (\bibinfo{year}{2020}).
\newblock \urlprefix\url{https://link.aps.org/doi/10.1103/PhysRevB.101.054439}.

\bibitem{KRoss_2011}
\bibinfo{author}{Ross, K.~A.}, \bibinfo{author}{Savary, L.},
  \bibinfo{author}{Gaulin, B.~D.} \& \bibinfo{author}{Balents, L.}
\newblock \bibinfo{title}{Quantum excitations in quantum spin ice}.
\newblock \emph{\bibinfo{journal}{Phys. Rev. X}} \textbf{\bibinfo{volume}{1}},
  \bibinfo{pages}{021002} (\bibinfo{year}{2011}).
\newblock \urlprefix\url{https://link.aps.org/doi/10.1103/PhysRevX.1.021002}.

\bibitem{BGao_2019}
\bibinfo{author}{Gao, B.} \emph{et~al.}
\newblock \bibinfo{title}{Experimental signatures of a three-dimensional
  quantum spin liquid in effective spin-$1/2$ {Ce$_2$Zr$_2$O$_7$} pyrochlore}.
\newblock \emph{\bibinfo{journal}{Nat. Phys.}} \textbf{\bibinfo{volume}{15}},
  \bibinfo{pages}{1052--1057} (\bibinfo{year}{2019}).
\newblock \urlprefix\url{https://doi.org/10.1038/s41567-019-0577-6}.

\bibitem{RSibille_2020}
\bibinfo{author}{Sibille, R.} \emph{et~al.}
\newblock \bibinfo{title}{A quantum liquid of magnetic octupoles on the
  pyrochlore lattice}.
\newblock \emph{\bibinfo{journal}{Nat. Phys.}} \textbf{\bibinfo{volume}{16}},
  \bibinfo{pages}{546--552} (\bibinfo{year}{2020}).
\newblock \urlprefix\url{https://doi.org/10.1038/s41567-020-0827-7}.

\bibitem{JahnTeller_1937}
\bibinfo{author}{Jahn, H.~A.} \& \bibinfo{author}{Teller, E.}
\newblock \bibinfo{title}{Stability of polyatomic molecules in degenerate
  electronic states - {I}—orbital degeneracy}.
\newblock \emph{\bibinfo{journal}{Proc. R. Soc. A}}
  \textbf{\bibinfo{volume}{161}}, \bibinfo{pages}{220--235}
  (\bibinfo{year}{1937}).
\newblock \urlprefix\url{https://doi.org/10.1098/rspa.1937.0142}.

\bibitem{KugelKhomski_1982}
\bibinfo{author}{Kugel, K.~I.} \& \bibinfo{author}{Khomski{\u\i}, D.}
\newblock \bibinfo{title}{The {J}ahn-{T}eller effect and magnetism: transition
  metal compounds}.
\newblock \emph{\bibinfo{journal}{Sov. Phys. Uspekhi}}
  \textbf{\bibinfo{volume}{25}}, \bibinfo{pages}{231} (\bibinfo{year}{1982}).
\newblock \urlprefix\url{https://doi.org/10.1070/pu1982v025n04abeh004537}.

\bibitem{YTokura_2000}
\bibinfo{author}{Tokura, Y.} \& \bibinfo{author}{Nagaosa, N.}
\newblock \bibinfo{title}{Orbital physics in transition-metal oxides}.
\newblock \emph{\bibinfo{journal}{Science}} \textbf{\bibinfo{volume}{288}},
  \bibinfo{pages}{462--468} (\bibinfo{year}{2000}).
\newblock \urlprefix\url{https://science.sciencemag.org/content/288/5465/462}.

\bibitem{Feiner1997}
\bibinfo{author}{Feiner, L.~F.}, \bibinfo{author}{Ole\ifmmode~\acute{s}\else
  \'{s}\fi{}, A.~M.} \& \bibinfo{author}{Zaanen, J.}
\newblock \bibinfo{title}{Quantum melting of magnetic order due to orbital
  fluctuations}.
\newblock \emph{\bibinfo{journal}{Phys. Rev. Lett.}}
  \textbf{\bibinfo{volume}{78}}, \bibinfo{pages}{2799--2802}
  (\bibinfo{year}{1997}).
\newblock \urlprefix\url{https://link.aps.org/doi/10.1103/PhysRevLett.78.2799}.

\bibitem{GKhaliullin_2000}
\bibinfo{author}{Khaliullin, G.} \& \bibinfo{author}{Maekawa, S.}
\newblock \bibinfo{title}{Orbital liquid in three-dimensional {M}ott insulator:
  {LaTiO}$_{3}$}.
\newblock \emph{\bibinfo{journal}{Phys. Rev. Lett.}}
  \textbf{\bibinfo{volume}{85}}, \bibinfo{pages}{3950--3953}
  (\bibinfo{year}{2000}).
\newblock \urlprefix\url{https://link.aps.org/doi/10.1103/PhysRevLett.85.3950}.

\bibitem{RFichtl_2005}
\bibinfo{author}{Fichtl, R.}, \bibinfo{author}{Lunkenheimer, P.},
  \bibinfo{author}{Hemberger, J.}, \bibinfo{author}{Tsurkan, V.} \&
  \bibinfo{author}{Loidl, A.}
\newblock \bibinfo{title}{Glassy freezing of orbital dynamics in
  {FeCr{$_2$}S{$_4$}} and {FeSc{$_2$}S{$_4$}}}.
\newblock \emph{\bibinfo{journal}{J. Non. Cryst. Solids}}
  \textbf{\bibinfo{volume}{351}}, \bibinfo{pages}{2793--2797}
  (\bibinfo{year}{2005}).
\newblock
  \urlprefix\url{https://www.sciencedirect.com/science/article/pii/S0022309305004710}.

\bibitem{GChen_2009}
\bibinfo{author}{Chen, G.}, \bibinfo{author}{Balents, L.} \&
  \bibinfo{author}{Schnyder, A.~P.}
\newblock \bibinfo{title}{Spin-orbital singlet and quantum critical point on
  the diamond lattice: {FeSc}$_{2}${S}$_{4}$}.
\newblock \emph{\bibinfo{journal}{Phys. Rev. Lett.}}
  \textbf{\bibinfo{volume}{102}}, \bibinfo{pages}{096406}
  (\bibinfo{year}{2009}).
\newblock
  \urlprefix\url{https://link.aps.org/doi/10.1103/PhysRevLett.102.096406}.

\bibitem{SNakatsuji_2012}
\bibinfo{author}{Nakatsuji, S.} \emph{et~al.}
\newblock \bibinfo{title}{Spin-orbital short-range order on a honeycomb-based
  lattice}.
\newblock \emph{\bibinfo{journal}{Science}} \textbf{\bibinfo{volume}{336}},
  \bibinfo{pages}{559--563} (\bibinfo{year}{2012}).
\newblock \urlprefix\url{https://science.sciencemag.org/content/336/6081/559}.

\bibitem{PCorboz_2012}
\bibinfo{author}{Corboz, P.}, \bibinfo{author}{Lajk\'o, M.},
  \bibinfo{author}{L\"auchli, A.~M.}, \bibinfo{author}{Penc, K.} \&
  \bibinfo{author}{Mila, F.}
\newblock \bibinfo{title}{Spin-orbital quantum liquid on the honeycomb
  lattice}.
\newblock \emph{\bibinfo{journal}{Phys. Rev. X}} \textbf{\bibinfo{volume}{2}},
  \bibinfo{pages}{041013} (\bibinfo{year}{2012}).
\newblock \urlprefix\url{https://link.aps.org/doi/10.1103/PhysRevX.2.041013}.

\bibitem{JahnTellerLiquid_2021}
\bibinfo{author}{Yu, J.-X.} \emph{et~al.}
\newblock \bibinfo{title}{Three {J}ahn-{T}eller states of matter in
  spin-crossover system {M}n(taa)}.
\newblock \emph{\bibinfo{journal}{Phys. Rev. Lett.}}
  \textbf{\bibinfo{volume}{124}}, \bibinfo{pages}{227201}
  (\bibinfo{year}{2020}).
\newblock
  \urlprefix\url{https://link.aps.org/doi/10.1103/PhysRevLett.124.227201}.

\bibitem{SBLee_2012}
\bibinfo{author}{Lee, S.}, \bibinfo{author}{Onoda, S.} \&
  \bibinfo{author}{Balents, L.}
\newblock \bibinfo{title}{Generic quantum spin ice}.
\newblock \emph{\bibinfo{journal}{Phys. Rev. B}} \textbf{\bibinfo{volume}{86}},
  \bibinfo{pages}{104412} (\bibinfo{year}{2012}).
\newblock \urlprefix\url{https://link.aps.org/doi/10.1103/PhysRevB.86.104412}.

\bibitem{RSchaffer_2013}
\bibinfo{author}{Schaffer, R.}, \bibinfo{author}{Bhattacharjee, S.} \&
  \bibinfo{author}{Kim, Y.~B.}
\newblock \bibinfo{title}{Spin-orbital liquids in non-{K}ramers magnets on the
  kagome lattice}.
\newblock \emph{\bibinfo{journal}{Phys. Rev. B}} \textbf{\bibinfo{volume}{88}},
  \bibinfo{pages}{174405} (\bibinfo{year}{2013}).
\newblock \urlprefix\url{https://link.aps.org/doi/10.1103/PhysRevB.88.174405}.

\bibitem{JRau_2019}
\bibinfo{author}{Rau, J.~G.} \& \bibinfo{author}{Gingras, M.~J.}
\newblock \bibinfo{title}{Frustrated quantum rare-earth pyrochlores}.
\newblock \emph{\bibinfo{journal}{Annu. Rev. Condens. Matter Phys.}}
  \textbf{\bibinfo{volume}{10}}, \bibinfo{pages}{357--86}
  (\bibinfo{year}{2019}).
\newblock
  \urlprefix\url{https://doi.org/10.1146/annurev-conmatphys022317-110520}.

\bibitem{HDZhou_2008}
\bibinfo{author}{Zhou, H.~D.} \emph{et~al.}
\newblock \bibinfo{title}{Dynamic spin ice: {Pr$_2$Sn$_2$O$_7$}}.
\newblock \emph{\bibinfo{journal}{Phys. Rev. Lett.}}
  \textbf{\bibinfo{volume}{101}}, \bibinfo{pages}{227204}
  (\bibinfo{year}{2008}).
\newblock
  \urlprefix\url{https://link.aps.org/doi/10.1103/PhysRevLett.101.227204}.

\bibitem{YMachida_2010}
\bibinfo{author}{Machida, Y.}, \bibinfo{author}{Nakatsuji, S.},
  \bibinfo{author}{Onoda, S.}, \bibinfo{author}{Tayama, T.} \&
  \bibinfo{author}{Sakakibara, T.}
\newblock \bibinfo{title}{Time-reversal symmetry breaking and spontaneous
  {H}all effect without magnetic dipole order}.
\newblock \emph{\bibinfo{journal}{Nature}} \textbf{\bibinfo{volume}{463}},
  \bibinfo{pages}{210--213} (\bibinfo{year}{2010}).
\newblock \urlprefix\url{https://doi.org/10.1038/nature08680}.

\bibitem{KKimura_2013}
\bibinfo{author}{Kimura, K.} \emph{et~al.}
\newblock \bibinfo{title}{Quantum fluctuations in spin-ice-like \przro}.
\newblock \emph{\bibinfo{journal}{Nat. Commun.}} \textbf{\bibinfo{volume}{4}},
  \bibinfo{pages}{1934} (\bibinfo{year}{2013}).
\newblock \urlprefix\url{https://doi.org/10.1038/ncomms2914}.

\bibitem{MCHatnean_2014}
\bibinfo{author}{Hatnean, M.~C.} \emph{et~al.}
\newblock \bibinfo{title}{Structural and magnetic properties of single-crystals
  of the geometrically frustrated zirconium pyrochlore, \przro}.
\newblock \emph{\bibinfo{journal}{Mater. Res. Express}}
  \textbf{\bibinfo{volume}{1}}, \bibinfo{pages}{026109} (\bibinfo{year}{2014}).
\newblock \urlprefix\url{http://dx.doi.org/10.1088/2053-1591/1/2/026109}.

\bibitem{SPetit_2016}
\bibinfo{author}{Petit, S.} \emph{et~al.}
\newblock \bibinfo{title}{Antiferroquadrupolar correlations in the quantum spin
  ice candidate \przro}.
\newblock \emph{\bibinfo{journal}{Phys. Rev. B}} \textbf{\bibinfo{volume}{94}},
  \bibinfo{pages}{165153} (\bibinfo{year}{2016}).
\newblock \urlprefix\url{https://link.aps.org/doi/10.1103/PhysRevB.94.165153}.

\bibitem{JJWen_2017}
\bibinfo{author}{Wen, J.-J.} \emph{et~al.}
\newblock \bibinfo{title}{Disordered route to the coulomb quantum spin liquid:
  Random transverse fields on spin ice in \przro}.
\newblock \emph{\bibinfo{journal}{Phys. Rev. Lett.}}
  \textbf{\bibinfo{volume}{118}}, \bibinfo{pages}{107206}
  (\bibinfo{year}{2017}).
\newblock
  \urlprefix\url{https://link.aps.org/doi/10.1103/PhysRevLett.118.107206}.

\bibitem{YTokiwa_2018}
\bibinfo{author}{Tokiwa, Y.} \emph{et~al.}
\newblock \bibinfo{title}{Discovery of emergent photon and monopoles in a
  quantum spin liquid}.
\newblock \emph{\bibinfo{journal}{J. Phys. Soc. Jpn.}}
  \textbf{\bibinfo{volume}{87}}, \bibinfo{pages}{064702}
  (\bibinfo{year}{2018}).
\newblock \urlprefix\url{https://doi.org/10.7566/JPSJ.87.064702}.

\bibitem{RSibille_2016}
\bibinfo{author}{Sibille, R.} \emph{et~al.}
\newblock \bibinfo{title}{Candidate quantum spin ice in the pyrochlore
  {Pr$_2$Hf$_2$O$_7$}}.
\newblock \emph{\bibinfo{journal}{Phys. Rev. B}} \textbf{\bibinfo{volume}{94}},
  \bibinfo{pages}{024436} (\bibinfo{year}{2016}).
\newblock \urlprefix\url{https://link.aps.org/doi/10.1103/PhysRevB.94.024436}.

\bibitem{CCastelnovo_2012}
\bibinfo{author}{Castelnovo, C.}, \bibinfo{author}{Moessner, R.} \&
  \bibinfo{author}{Sondhi, S.}
\newblock \bibinfo{title}{Spin ice, fractionalization, and topological order}.
\newblock \emph{\bibinfo{journal}{Annu. Rev. Condens. Matter Phys.}}
  \textbf{\bibinfo{volume}{3}}, \bibinfo{pages}{35--55} (\bibinfo{year}{2012}).
\newblock
  \urlprefix\url{https://doi.org/10.1146/annurev-conmatphys-020911-125058}.

\bibitem{CCastelnovo_2008}
\bibinfo{author}{Castelnovo, C.}, \bibinfo{author}{Moessner, R.} \&
  \bibinfo{author}{Sondhi, S.~L.}
\newblock \bibinfo{title}{Magnetic monopoles in spin ice}.
\newblock \emph{\bibinfo{journal}{Nature}} \textbf{\bibinfo{volume}{451}},
  \bibinfo{pages}{42--45} (\bibinfo{year}{2008}).
\newblock \urlprefix\url{https://doi.org/10.1038/nature06433}.

\bibitem{spinorbitalsinglet_2015}
\bibinfo{author}{Laurita, N.~J.} \emph{et~al.}
\newblock \bibinfo{title}{Singlet-triplet excitations and long-range
  entanglement in the spin-orbital liquid candidate {FeSc$_2$S$_4$}}.
\newblock \emph{\bibinfo{journal}{Phys. Rev. Lett.}}
  \textbf{\bibinfo{volume}{114}}, \bibinfo{pages}{207201}
  (\bibinfo{year}{2015}).
\newblock
  \urlprefix\url{https://link.aps.org/doi/10.1103/PhysRevLett.114.207201}.

\bibitem{APatri_2020}
\bibinfo{author}{Patri, A.~S.}, \bibinfo{author}{Hosoi, M.},
  \bibinfo{author}{Lee, S.} \& \bibinfo{author}{Kim, Y.~B.}
\newblock \bibinfo{title}{Theory of magnetostriction for multipolar quantum
  spin ice in pyrochlore materials}.
\newblock \emph{\bibinfo{journal}{Phys. Rev. Res.}}
  \textbf{\bibinfo{volume}{2}}, \bibinfo{pages}{033015} (\bibinfo{year}{2020}).
\newblock
  \urlprefix\url{https://link.aps.org/doi/10.1103/PhysRevResearch.2.033015}.

\bibitem{SMKoohpayeh_2014}
\bibinfo{author}{Koohpayeh, S.~M.}, \bibinfo{author}{Wen, J.-J.},
  \bibinfo{author}{Trump, B.~A.}, \bibinfo{author}{Broholm, C.~L.} \&
  \bibinfo{author}{McQueen, T.~M.}
\newblock \bibinfo{title}{Synthesis, floating zone crystal growth and
  characterization of the quantum spin ice \przro{} pyrochlore}.
\newblock \emph{\bibinfo{journal}{J. Cryst. Growth}}
  \textbf{\bibinfo{volume}{402}}, \bibinfo{pages}{291--298}
  (\bibinfo{year}{2014}).
\newblock \urlprefix\url{https://doi.org/10.1016/j.jcrysgro.2014.06.037}.

\bibitem{NMartin_2017}
\bibinfo{author}{Martin, N.} \emph{et~al.}
\newblock \bibinfo{title}{Disorder and quantum spin ice}.
\newblock \emph{\bibinfo{journal}{Phys. Rev. X}} \textbf{\bibinfo{volume}{7}},
  \bibinfo{pages}{041028} (\bibinfo{year}{2017}).
\newblock \urlprefix\url{https://link.aps.org/doi/10.1103/PhysRevX.7.041028}.

\bibitem{LSavary_2017}
\bibinfo{author}{Savary, L.} \& \bibinfo{author}{Balents, L.}
\newblock \bibinfo{title}{Disorder-induced quantum spin liquid in spin ice
  pyrochlores}.
\newblock \emph{\bibinfo{journal}{Phys. Rev. Lett.}}
  \textbf{\bibinfo{volume}{118}}, \bibinfo{pages}{087203}
  (\bibinfo{year}{2017}).
\newblock
  \urlprefix\url{https://link.aps.org/doi/10.1103/PhysRevLett.118.087203}.

\bibitem{OBenton_2018}
\bibinfo{author}{Benton, O.}
\newblock \bibinfo{title}{Instabilities of a {U(1)} quantum spin liquid in
  disordered non-{K}ramers pyrochlores}.
\newblock \emph{\bibinfo{journal}{Phys. Rev. Lett.}}
  \textbf{\bibinfo{volume}{121}}, \bibinfo{pages}{037203}
  (\bibinfo{year}{2018}).
\newblock
  \urlprefix\url{https://link.aps.org/doi/10.1103/PhysRevLett.121.037203}.

\bibitem{TSakakibara_2003}
\bibinfo{author}{Sakakibara, T.}, \bibinfo{author}{Tayama, T.},
  \bibinfo{author}{Hiroi, Z.}, \bibinfo{author}{Matsuhira, K.} \&
  \bibinfo{author}{Takagi, S.}
\newblock \bibinfo{title}{Observation of a liquid-gas-type transition in the
  pyrochlore spin ice compound {Dy$_2$Ti$_2$O$_7$} in a magnetic field}.
\newblock \emph{\bibinfo{journal}{Phys. Rev. Lett.}}
  \textbf{\bibinfo{volume}{90}}, \bibinfo{pages}{207205}
  (\bibinfo{year}{2003}).
\newblock
  \urlprefix\url{https://link.aps.org/doi/10.1103/PhysRevLett.90.207205}.

\bibitem{TABojesen_2017}
\bibinfo{author}{Bojesen, T.~A.} \& \bibinfo{author}{Onoda, S.}
\newblock \bibinfo{title}{Quantum spin ice under a [111] magnetic field: From
  pyrochlore to kagome}.
\newblock \emph{\bibinfo{journal}{Phys. Rev. Lett.}}
  \textbf{\bibinfo{volume}{119}}, \bibinfo{pages}{227204}
  (\bibinfo{year}{2017}).
\newblock
  \urlprefix\url{https://link.aps.org/doi/10.1103/PhysRevLett.119.227204}.

\bibitem{IDzyaloshinsky_1958}
\bibinfo{author}{Dzyaloshinsky, I.}
\newblock \bibinfo{title}{A thermodynamic theory of “weak” ferromagnetism
  of antiferromagnetics}.
\newblock \emph{\bibinfo{journal}{J. Phys. Chem. Solids}}
  \textbf{\bibinfo{volume}{4}}, \bibinfo{pages}{241--255}
  (\bibinfo{year}{1958}).
\newblock
  \urlprefix\url{https://www.sciencedirect.com/science/article/pii/0022369758900763}.

\bibitem{TMoriya_1960}
\bibinfo{author}{Moriya, T.}
\newblock \bibinfo{title}{Anisotropic superexchange interaction and weak
  ferromagnetism}.
\newblock \emph{\bibinfo{journal}{Phys. Rev.}} \textbf{\bibinfo{volume}{120}},
  \bibinfo{pages}{91--98} (\bibinfo{year}{1960}).
\newblock \urlprefix\url{https://link.aps.org/doi/10.1103/PhysRev.120.91}.

\bibitem{ASarkar_2014}
\bibinfo{author}{Sarkar, A.} \& \bibinfo{author}{Mukhopadhyay, S.}
\newblock \bibinfo{title}{Dynamics of electrically polarized magnetic monopoles
  in spin ice}.
\newblock \emph{\bibinfo{journal}{Phys. Rev. B}} \textbf{\bibinfo{volume}{90}},
  \bibinfo{pages}{165129} (\bibinfo{year}{2014}).
\newblock \urlprefix\url{https://link.aps.org/doi/10.1103/PhysRevB.90.165129}.

\bibitem{Lin_2015}
\bibinfo{author}{Lin, L.} \emph{et~al.}
\newblock \bibinfo{title}{Experimental observation of magnetoelectricity in
  spin ice {Dy$_2$Ti$_2$O$_7$}}.
\newblock \emph{\bibinfo{journal}{New J. Phys.}} \textbf{\bibinfo{volume}{17}},
  \bibinfo{pages}{123018} (\bibinfo{year}{2015}).
\newblock \urlprefix\url{https://doi.org/10.1088/1367-2630/17/12/123018}.

\bibitem{khomskii2012electric}
\bibinfo{author}{Khomskii, D.}
\newblock \bibinfo{title}{Electric dipoles on magnetic monopoles in spin ice}.
\newblock \emph{\bibinfo{journal}{Nat. Commun.}} \textbf{\bibinfo{volume}{3}},
  \bibinfo{pages}{904} (\bibinfo{year}{2012}).
\newblock \urlprefix\url{https://doi.org/10.1038/ncomms1904}.

\bibitem{MSaito_2005}
\bibinfo{author}{Saito, M.}, \bibinfo{author}{Higashinaka, R.} \&
  \bibinfo{author}{Maeno, Y.}
\newblock \bibinfo{title}{Magnetodielectric response of the spin-ice
  {Dy$_2$Ti$_2$O$_7$}}.
\newblock \emph{\bibinfo{journal}{Phys. Rev. B}} \textbf{\bibinfo{volume}{72}},
  \bibinfo{pages}{144422} (\bibinfo{year}{2005}).
\newblock \urlprefix\url{https://link.aps.org/doi/10.1103/PhysRevB.72.144422}.

\bibitem{SBhattacharjee_2016}
\bibinfo{author}{Bhattacharjee, S.} \emph{et~al.}
\newblock \bibinfo{title}{Acoustic signatures of the phases and phase
  transitions in {Yb$_2$Ti$_2$O$_7$}}.
\newblock \emph{\bibinfo{journal}{Phys. Rev. B}} \textbf{\bibinfo{volume}{93}},
  \bibinfo{pages}{144412} (\bibinfo{year}{2016}).
\newblock \urlprefix\url{https://link.aps.org/doi/10.1103/PhysRevB.93.144412}.

\bibitem{SBhattacharjee_2011}
\bibinfo{author}{Bhattacharjee, S.} \emph{et~al.}
\newblock \bibinfo{title}{Interplay of spin and lattice degrees of freedom in
  the frustrated antiferromagnet {CdCr$_2$O$_4$}: High-field and
  temperature-induced anomalies of the elastic constants}.
\newblock \emph{\bibinfo{journal}{Phys. Rev. B}} \textbf{\bibinfo{volume}{83}},
  \bibinfo{pages}{184421} (\bibinfo{year}{2011}).
\newblock \urlprefix\url{https://link.aps.org/doi/10.1103/PhysRevB.83.184421}.

\bibitem{SErfanifam_2014}
\bibinfo{author}{Erfanifam, S.} \emph{et~al.}
\newblock \bibinfo{title}{Ultrasonic investigations of the spin ices
  {Dy$_2$Ti$_2$O$_7$} and {Ho$_2$Ti$_2$O$_7$} in and out of equilibrium}.
\newblock \emph{\bibinfo{journal}{Phys. Rev. B}} \textbf{\bibinfo{volume}{90}},
  \bibinfo{pages}{064409} (\bibinfo{year}{2014}).
\newblock \urlprefix\url{https://link.aps.org/doi/10.1103/PhysRevB.90.064409}.

\bibitem{ABanerjee_2008}
\bibinfo{author}{Banerjee, A.}, \bibinfo{author}{Isakov, S.~V.},
  \bibinfo{author}{Damle, K.} \& \bibinfo{author}{Kim, Y.~B.}
\newblock \bibinfo{title}{Unusual liquid state of hard-core bosons on the
  pyrochlore lattice}.
\newblock \emph{\bibinfo{journal}{Phys. Rev. Lett.}}
  \textbf{\bibinfo{volume}{100}}, \bibinfo{pages}{047208}
  (\bibinfo{year}{2008}).
\newblock
  \urlprefix\url{https://link.aps.org/doi/10.1103/PhysRevLett.100.047208}.

\bibitem{OBenton_2012}
\bibinfo{author}{Benton, O.}, \bibinfo{author}{Sikora, O.} \&
  \bibinfo{author}{Shannon, N.}
\newblock \bibinfo{title}{Seeing the light: Experimental signatures of emergent
  electromagnetism in a quantum spin ice}.
\newblock \emph{\bibinfo{journal}{Phys. Rev. B}} \textbf{\bibinfo{volume}{86}},
  \bibinfo{pages}{075154} (\bibinfo{year}{2012}).
\newblock \urlprefix\url{https://link.aps.org/doi/10.1103/PhysRevB.86.075154}.

\bibitem{ASeth_2022}
\bibinfo{author}{Seth, A.}, \bibinfo{author}{Bhattacharjee, S.} \&
  \bibinfo{author}{Moessner, R.}
\newblock \bibinfo{title}{Probing emergent {QED} in quantum spin ice via
  {R}aman scattering of phonons: shallow inelastic scattering and pair
  production} (\bibinfo{year}{2022}).
\newblock \urlprefix\url{https://arxiv.org/abs/2202.03455}.

\newpage
\bibitem{Sheldrick_2008}
\bibinfo{author}{Sheldrick, G.~M.}
\newblock \bibinfo{title}{A short history of shelx}.
\newblock \emph{\bibinfo{journal}{Acta Crystallogr. A.}}
  \textbf{\bibinfo{volume}{64}}, \bibinfo{pages}{112--122}
  (\bibinfo{year}{2008}).
\newblock \urlprefix\url{https://doi.org/10.1107/S0108767307043930}.

\bibitem{MBurla_2005}
\bibinfo{author}{Burla, M.~C.} \emph{et~al.}
\newblock \bibinfo{title}{{SIR}2004: an improved tool for crystal structure
  determination and refinement}.
\newblock \emph{\bibinfo{journal}{J. Appl. Cryst.}}
  \textbf{\bibinfo{volume}{38}}, \bibinfo{pages}{381--388}
  (\bibinfo{year}{2005}).
\newblock \urlprefix\url{https://doi.org/10.1107/S002188980403225X}.

\bibitem{Tabira_2000}
\bibinfo{author}{Tabira, Y.}, \bibinfo{author}{Withers, R.~L.},
  \bibinfo{author}{Minervini, L.} \& \bibinfo{author}{Grimes, R.~W.}
\newblock \bibinfo{title}{Systematic structural change in selected rare earth
  oxide pyrochlores as determined by wide-angle {CBED} and a comparison with
  the results of atomistic computer simulation}.
\newblock \emph{\bibinfo{journal}{J. Solid State Chem.}}
  \textbf{\bibinfo{volume}{153}}, \bibinfo{pages}{16--25}
  (\bibinfo{year}{2000}).
\newblock \urlprefix\url{https://doi.org/10.1006/jssc.2000.8712}.

\bibitem{MSakata_1990}
\bibinfo{author}{Sakata, M.} \& \bibinfo{author}{Sato, M.}
\newblock \bibinfo{title}{Accurate structure analysis by the maximum-entropy
  method}.
\newblock \emph{\bibinfo{journal}{Acta Crystallogr. A}}
  \textbf{\bibinfo{volume}{46}}, \bibinfo{pages}{263--270}
  (\bibinfo{year}{1990}).
\newblock \urlprefix\url{https://doi.org/10.1107/S0108767389012377}.

\bibitem{RKuchler_2012}
\bibinfo{author}{Küchler, R.}, \bibinfo{author}{Bauer, T.},
  \bibinfo{author}{Brando, M.} \& \bibinfo{author}{Steglich, F.}
\newblock \bibinfo{title}{A compact and miniaturized high resolution
  capacitance dilatometer for measuring thermal expansion and
  magnetostriction}.
\newblock \emph{\bibinfo{journal}{Rev. Sci. Instrum.}}
  \textbf{\bibinfo{volume}{83}}, \bibinfo{pages}{095102}
  (\bibinfo{year}{2012}).
\newblock \urlprefix\url{https://doi.org/10.1063/1.4748864}.

\bibitem{TSakakibara_1994}
\bibinfo{author}{Sakakibara, T.}, \bibinfo{author}{Mitamura, H.},
  \bibinfo{author}{Tayama, T.} \& \bibinfo{author}{Amitsuka, H.}
\newblock \bibinfo{title}{Faraday force magnetometer for high-sensitivity
  magnetization measurements at very low temperatures and high fields}.
\newblock \emph{\bibinfo{journal}{Jpn. J. Appl. Phys}}
  \textbf{\bibinfo{volume}{33}}, \bibinfo{pages}{5067--5072}
  (\bibinfo{year}{1994}).
\newblock \urlprefix\url{http://dx.doi.org/10.1143/JJAP.33.5067}.

\bibitem{AAharoni_1998}
\bibinfo{author}{Aharoni, A.}
\newblock \bibinfo{title}{Demagnetizing factors for rectangular ferromagnetic
  prisms}.
\newblock \emph{\bibinfo{journal}{J. Appl. Phys.}}
  \textbf{\bibinfo{volume}{83}}, \bibinfo{pages}{3432--3434}
  (\bibinfo{year}{1998}).
\newblock \urlprefix\url{https://doi.org/10.1063/1.367113}.

\bibitem{KKimura2_2013}
\bibinfo{author}{Kimura, K.} \& \bibinfo{author}{Nakatsuji, S.}
\newblock \bibinfo{title}{Magnetic and thermal properties of the single
  crystalline \przro{} in a [111] field}.
\newblock \emph{\bibinfo{journal}{JPS Conf. Proc.}}
  \textbf{\bibinfo{volume}{3}}, \bibinfo{pages}{014027} (\bibinfo{year}{2014}).
\newblock
  \urlprefix\url{https://journals.jps.jp/doi/abs/10.7566/JPSCP.3.014027}.

\bibitem{VVleck_1932}
\bibinfo{author}{Van~Vleck, J.~H.}
\newblock \bibinfo{title}{The theory of electric and magnetic
  susceptibilities}.
\newblock \emph{\bibinfo{journal}{Nature}} \textbf{\bibinfo{volume}{130}},
  \bibinfo{pages}{490--491} (\bibinfo{year}{1932}).
\newblock \urlprefix\url{https://doi.org/10.1038/130490a0}.

\bibitem{YNakanishi_2011}
\bibinfo{author}{Nakanishi, Y.} \emph{et~al.}
\newblock \bibinfo{title}{Elastic properties of the rare-earth dititanates
  {R$_{2}$Ti$_{2}$O$_{7}$} (${R}=\text{Tb, Dy, and Ho}$)}.
\newblock \emph{\bibinfo{journal}{Phys. Rev. B}} \textbf{\bibinfo{volume}{83}},
  \bibinfo{pages}{184434} (\bibinfo{year}{2011}).
\newblock \urlprefix\url{https://link.aps.org/doi/10.1103/PhysRevB.83.184434}.

\bibitem{JKondo_1961}
\bibinfo{author}{Kondo, J.}
\newblock \bibinfo{title}{Internal magnetic field in rare earth metals}.
\newblock \emph{\bibinfo{journal}{J. Phys. Soc. Japan}}
  \textbf{\bibinfo{volume}{16}}, \bibinfo{pages}{1690--1691}
  (\bibinfo{year}{1961}).
\newblock \urlprefix\url{https://doi.org/10.1143/JPSJ.16.1690}.

\bibitem{IMirebeau_2005}
\bibinfo{author}{Mirebeau, I.} \emph{et~al.}
\newblock \bibinfo{title}{Ordered spin ice state and magnetic fluctuations in
  {Tb$_2$Sn$_2$O$_7$}}.
\newblock \emph{\bibinfo{journal}{Phys. Rev. Lett.}}
  \textbf{\bibinfo{volume}{94}}, \bibinfo{pages}{246402}
  (\bibinfo{year}{2005}).
\newblock
  \urlprefix\url{https://link.aps.org/doi/10.1103/PhysRevLett.94.246402}.

\bibitem{YXu_2021}
\bibinfo{author}{Xu, Y.} \emph{et~al.}
\newblock \bibinfo{title}{Importance of dynamic lattice effects for crystal
  field excitations in the quantum spin ice candidate {Pr$_2$Zr$_2$O$_7$}}.
\newblock \emph{\bibinfo{journal}{Phys. Rev. B}}
  \textbf{\bibinfo{volume}{104}}, \bibinfo{pages}{075125}
  (\bibinfo{year}{2021}).
\newblock \urlprefix\url{https://link.aps.org/doi/10.1103/PhysRevB.104.075125}.

\bibitem{YXu_2022}
\bibinfo{author}{Xu, Y.} \emph{et~al.}
\newblock \bibinfo{title}{Phonon spectrum of {Pr$_2$Zr$_2$O$_7$} and
  {Pr$_2$Ir$_2$O$_7$} as evidence of coupling of the lattice with electronic
  and magnetic degrees of freedom}.
\newblock \emph{\bibinfo{journal}{Phys. Rev. B}}
  \textbf{\bibinfo{volume}{105}}, \bibinfo{pages}{075137}
  (\bibinfo{year}{2022}).
\newblock \urlprefix\url{https://link.aps.org/doi/10.1103/PhysRevB.105.075137}.

\bibitem{KMatsuhira_2009}
\bibinfo{author}{Matsuhira, K.} \emph{et~al.}
\newblock \bibinfo{title}{Spin freezing in the pyrochlore antiferromagnet
  \przro.}
\newblock \emph{\bibinfo{journal}{J. Phys. Conf. Ser.}}
  \textbf{\bibinfo{volume}{145}}, \bibinfo{pages}{012031}
  (\bibinfo{year}{2009}).
\newblock \urlprefix\url{http://dx.doi.org/10.1088/1742-6596/145/1/012031}.

\end{thebibliography}

\begin{thebibliography}{10}
\expandafter\ifx\csname url\endcsname\relax
  \def\url#1{\texttt{#1}}\fi
\expandafter\ifx\csname urlprefix\endcsname\relax\def\urlprefix{URL }\fi
\providecommand{\bibinfo}[2]{#2}
\providecommand{\eprint}[2][]{\url{#2}}

\bibitem{KKimura_2013}
\bibinfo{author}{Kimura, K.} \emph{et~al.}
\newblock \bibinfo{title}{Quantum fluctuations in spin-ice-like \przro}.
\newblock \emph{\bibinfo{journal}{Nat. Commun.}} \textbf{\bibinfo{volume}{4}},
  \bibinfo{pages}{1934} (\bibinfo{year}{2013}).
\newblock \urlprefix\url{https://doi.org/10.1038/ncomms2914}.

\bibitem{SPetit_2016}
\bibinfo{author}{Petit, S.} \emph{et~al.}
\newblock \bibinfo{title}{Antiferroquadrupolar correlations in the quantum spin
  ice candidate \przro}.
\newblock \emph{\bibinfo{journal}{Phys. Rev. B}} \textbf{\bibinfo{volume}{94}},
  \bibinfo{pages}{165153} (\bibinfo{year}{2016}).
\newblock \urlprefix\url{https://link.aps.org/doi/10.1103/PhysRevB.94.165153}.

\bibitem{SBLee_2012}
\bibinfo{author}{Lee, S.}, \bibinfo{author}{Onoda, S.} \&
  \bibinfo{author}{Balents, L.}
\newblock \bibinfo{title}{Generic quantum spin ice}.
\newblock \emph{\bibinfo{journal}{Phys. Rev. B}} \textbf{\bibinfo{volume}{86}},
  \bibinfo{pages}{104412} (\bibinfo{year}{2012}).
\newblock \urlprefix\url{https://link.aps.org/doi/10.1103/PhysRevB.86.104412}.

\bibitem{SBhattacharjee_2011}
\bibinfo{author}{Bhattacharjee, S.} \emph{et~al.}
\newblock \bibinfo{title}{Interplay of spin and lattice degrees of freedom in
  the frustrated antiferromagnet {CdCr$_2$O$_4$}: High-field and
  temperature-induced anomalies of the elastic constants}.
\newblock \emph{\bibinfo{journal}{Phys. Rev. B}} \textbf{\bibinfo{volume}{83}},
  \bibinfo{pages}{184421} (\bibinfo{year}{2011}).
\newblock \urlprefix\url{https://link.aps.org/doi/10.1103/PhysRevB.83.184421}.

\bibitem{LSavary_2017}
\bibinfo{author}{Savary, L.} \& \bibinfo{author}{Balents, L.}
\newblock \bibinfo{title}{Disorder-induced quantum spin liquid in spin ice
  pyrochlores}.
\newblock \emph{\bibinfo{journal}{Phys. Rev. Lett.}}
  \textbf{\bibinfo{volume}{118}}, \bibinfo{pages}{087203}
  (\bibinfo{year}{2017}).
\newblock
  \urlprefix\url{https://link.aps.org/doi/10.1103/PhysRevLett.118.087203}.

\bibitem{NMartin_2017}
\bibinfo{author}{Martin, N.} \emph{et~al.}
\newblock \bibinfo{title}{Disorder and quantum spin ice}.
\newblock \emph{\bibinfo{journal}{Phys. Rev. X}} \textbf{\bibinfo{volume}{7}},
  \bibinfo{pages}{041028} (\bibinfo{year}{2017}).
\newblock \urlprefix\url{https://link.aps.org/doi/10.1103/PhysRevX.7.041028}.

\bibitem{CCastelnovo_2012}
\bibinfo{author}{Castelnovo, C.}, \bibinfo{author}{Moessner, R.} \&
  \bibinfo{author}{Sondhi, S.}
\newblock \bibinfo{title}{Spin ice, fractionalization, and topological order}.
\newblock \emph{\bibinfo{journal}{Annual Review of Condensed Matter Physics}}
  \textbf{\bibinfo{volume}{3}}, \bibinfo{pages}{35--55} (\bibinfo{year}{2012}).
\newblock
  \urlprefix\url{https://doi.org/10.1146/annurev-conmatphys-020911-125058}.

\bibitem{MJPGingras_2014}
\bibinfo{author}{Gingras, M. J.~P.} \& \bibinfo{author}{McClarty, P.~A.}
\newblock \bibinfo{title}{Quantum spin ice: a search for gapless quantum spin
  liquids in pyrochlore magnets}.
\newblock \emph{\bibinfo{journal}{Rep. Prog. Phys.}}
  \textbf{\bibinfo{volume}{77}}, \bibinfo{pages}{056501}
  (\bibinfo{year}{2014}).
\newblock \urlprefix\url{https://doi.org/10.1088/0034-4885/77/5/056501}.

\bibitem{banks1979finite}
\bibinfo{author}{Banks, T.} \& \bibinfo{author}{Rabinovici, E.}
\newblock \bibinfo{title}{Finite-temperature behavior of the lattice abelian
  {H}iggs model}.
\newblock \emph{\bibinfo{journal}{Nuclear Physics B}}
  \textbf{\bibinfo{volume}{160}}, \bibinfo{pages}{349--379}
  (\bibinfo{year}{1979}).
\newblock \urlprefix\url{https://doi.org/10.1016/0550-3213(79)90064-6}.

\bibitem{SBhattacharjee_2016}
\bibinfo{author}{Bhattacharjee, S.} \emph{et~al.}
\newblock \bibinfo{title}{Acoustic signatures of the phases and phase
  transitions in {Yb$_2$Ti$_2$O$_7$}}.
\newblock \emph{\bibinfo{journal}{Phys. Rev. B}} \textbf{\bibinfo{volume}{93}},
  \bibinfo{pages}{144412} (\bibinfo{year}{2016}).
\newblock \urlprefix\url{https://link.aps.org/doi/10.1103/PhysRevB.93.144412}.

\end{thebibliography}
\end{document}